\documentclass[journal]{IEEEtran}
\usepackage{float}
\usepackage{graphicx}
\usepackage{subfigure}
\usepackage{color}
\usepackage{amssymb}
\usepackage{amsmath}
\allowdisplaybreaks
\usepackage{algorithm}
\usepackage{algorithmic}
\makeatletter
\let\FAS@orig@fs@ruled\fs@ruled
\renewcommand{\fs@ruled}{%
  \FAS@orig@fs@ruled
  \let\FAS@orig@fs@pre\@fs@pre
  \let\FAS@orig@fs@post\@fs@post
  \def\@fs@pre{\begingroup\color{black}\FAS@orig@fs@pre}%
  \def\@fs@post{\FAS@orig@fs@post\endgroup}%
}
\makeatother
\usepackage{bm}
\usepackage[colorlinks,citecolor=blue,linkcolor=red,urlcolor=blue]{hyperref}
\usepackage{colortbl}
\usepackage{dashbox}
\usepackage{lettrine}

\begin{document}
\title{Can Fluid Antenna Systems and Active RIS Assist SWIPT? A Joint Optimization Approach}
\author{Zhenguan~Wu,
Xianhua~Yu,
Tuo~Wu,
Maged~Elkashlan,
Kin-Fai~Tong,~\IEEEmembership{Fellow,~IEEE,}
Kai-Kit~Wong,~\IEEEmembership{Fellow,~IEEE,} and
Hyundong~Shin,~\IEEEmembership{Fellow,~IEEE}
\vspace{-9mm}
\thanks{(\textit{Corresponding author: X. Yu.})}
\thanks{Z. Wu and X. Yu are with the School of Electrical Engineering and Intelligentization, Dongguan University of Technology, Dongguan, China (e-mail: ${\rm wuzhenguan@dgut.edu.cn}$; ${\rm xianhuacn@foxmail.com}$). T. Wu is with the School of Electronic and Information Engineering, South China University of Technology, Guangzhou 510640, China (e-mail: ${\rm wutuo@scut.edu.cn}$). M. Elkashlan is with the School of Electronic Engineering and Computer Science, Queen Mary University of London, London E1 4NS, U.K. (e-mail: ${\rm maged.elkashlan@qmul.ac.uk}$). K.-F. Tong is with the School of Science and Technology, Hong Kong Metropolitan University, Hong Kong SAR, China (e-mail: ${\rm ktong@hkmu.edu.hk}$). K.-K. Wong is with the Department of Electronic and Electrical Engineering, University College London, WC1E 6BT London, U.K., and also affiliated with the Department of Electronic Engineering, Kyung Hee University, Yongin-si, Gyeonggi-do 17104, Republic of Korea (e-mail: ${\rm kai\mbox{-}kit.wong@ucl.ac.uk}$). H. Shin is with the Department of Electronic Engineering, Kyung Hee University, Yongin-si, Gyeonggi-do 17104, Korea (e-mail: ${\rm hshin@khu.ac.kr}$).}}
\maketitle

\begin{abstract}
\textcolor{black}{This paper studies rate maximization in simultaneous wireless information and power transfer (SWIPT) systems integrating fluid antenna systems (FAS) and active reconfigurable intelligent surfaces (ARIS). We formulate information receiver (IR) rate maximization subject to base station (BS) transmit power and ARIS output power budgets and a minimum harvested power requirement at the energy receiver (ER). BS and receiver antenna positions and ARIS coefficients jointly affect the information and energy channels, amplified noise, and ARIS output power, creating coupled nonconvex subproblems. We develop an alternating-optimization (AO) algorithm with separate updates for transmit beamforming, ARIS coefficients, and antenna positions within their prescribed regions. For position updates, successive convex approximation (SCA) uses closed-form Hessian spectral norm bounds to construct conservative quadratic surrogates without numerical curvature searches. ARIS coefficient updates combine fractional programming (FP) with sequential rank-one constraint relaxation (SRCR). Numerical comparisons with FAS-only and fixed-position ARIS benchmarks show rate benefits under the considered model and tested settings. Under the adopted surface power accounting, the proposed design achieves its largest observed relative rate gain over the budget-matched passive benchmark at low BS transmit powers. FAS position optimization provides larger relative rate gains over fixed-position ARIS when fewer BS antennas or ARIS elements are available. Varying the minimum harvested power requirement reveals numerically achievable tradeoffs between IR rate and harvested power.}
\end{abstract}


\vspace{-2mm}
\section{Introduction}
\IEEEPARstart{I}{n future}-generation wireless networks, improving spectral and energy efficiencies while keeping hardware cost and power consumption under control remains a critical challenge. A promising research direction is to treat the physical position of each antenna as a design variable rather than a fixed parameter. Fluid antenna systems (FAS), first introduced by Wong {\em et al.}~\cite{wong2020fluid,wong2020performance}, allow each radiating element to move freely (either electronically or mechanically) within a preset region so that the antenna position can be adapted to respond to the instantaneous channel state \cite{wong2022bruce,new2024tutorial,NewJSAC26,LuFAS25,lu2025_fluid_antennas_mag,wu2025principles,Bepari-2026}. Rather than assigning a separate radio-frequency (RF) chain to each antenna element, FAS connects a single RF chain to a given physical aperture and can freely reposition the radiating element amongst a set of candidate locations called \emph{ports}. In practice, hardware realizations for FAS can span a wide range, from mechanically movable elements~\cite{zhu2024historical} and liquid-based antennas~\cite{shen2026design,wang2026_em_reconfig_fas} to reconfigurable pixel-based designs \cite{zhang2025pixel,liu2025_wideband_pixel_fas,wong2026_pixel_meet_fas} and metamaterial-based structures \cite{Liu-meta,Zhang-jsac2026}.%

In recent years, progress has been made to understand the diversity order performance of FAS \cite{new2023fluid,Ghadi23copula,GhadiCopula24,BC24}. In \cite{new2023information}, the diversity and multiplexing tradeoff for the fluid multiple-input multiple-output (MIMO) setup has further been studied. In \cite{wu2026scalable}, scalable FAS was introduced as a new paradigm for array signal processing. Moreover, channel state information (CSI) is evidently important for the operation of FAS and CSI estimation has been investigated in \cite{XuCE24,NewCE25}. Position reconfigurability enabled by FAS has also led to a new method to interference mitigation under the umbrella of fluid antenna multiple access (FAMA) \cite{wong2021fluid,WongsFAMA,fama-overview2026}. More recent works have extended FAS to security \cite{tang2023_secret_fas,ghadi2024physical}, and integrated sensing and communication (ISAC) \cite{WangISAC24,zou2024shifting,zhou2024_fas_isac_wcl}.

On the other hand, reconfigurable intelligent surfaces (RISs) have attracted considerable research attention as a key enabling technology for future wireless networks~\cite{wu2021intelligent,yu2024phase,yu2026phase}. By deploying a planar array of low-cost passive reflecting elements, each capable of inducing a controllable phase shift on the incident signal, RIS can flexibly reshape the wireless channel and create favorable propagation conditions without requiring active RF components. Nevertheless, passive RIS inherits the double path loss effect, meaning that the end-to-end gain may be unsatisfactory unless a large number of elements are used. Active RIS (ARIS) addresses this issue by integrating a low-power amplifier into each reflecting element, enabling both phase control and reflected signal amplification \cite{long2021active,zhang2022active}.

Simultaneous wireless information and power transfer (SWIPT) is important for energy-constrained wireless networks \cite{clerckx2021wireless,wei2021resource}. Information decoding requires an adequate signal-to-noise ratio (SNR), whereas energy harvesting depends on received RF power. Spatially separated information and energy receivers may favor different beamforming and reflection configurations under finite power budgets. Several studies have introduced RIS into SWIPT to coordinate information reception and energy delivery \cite{zhao2021irs,khalili2021multi}.

\textcolor{black}{Active-RIS-assisted SWIPT~\cite{ren2023transmission} optimizes transmission with fixed BS and receiver antenna positions. FAS-assisted SWIPT~\cite{zhou2025fluid} jointly optimizes beamforming and BS, IR, and ER positions without an RIS. The passive-RIS-aided FAS system in \cite{ghadi2024ris} considers neither active amplification nor SWIPT. The rate-only FAS-ARIS design \cite{yao2025fas} optimizes BS positions and ARIS coefficients for a fixed-antenna receiver, without an ER or harvested power requirement. Table~\ref{tab:closest_works} compares the closest designs and their position-related optimization methods. The remaining question is how to coordinate BS and receiver positioning with active reflection when information transmission, harvested power, and ARIS output power must be considered jointly.}

\begin{table*}[t]
\centering
\color{black}
\caption{Comparison of the optimization scope with the closest works.}
\label{tab:closest_works}
\renewcommand{\arraystretch}{1.18}
\setlength{\tabcolsep}{3pt}
\footnotesize
\begin{tabular}{p{0.07\textwidth} p{0.22\textwidth} p{0.31\textwidth} p{0.34\textwidth}}
\hline
\textbf{Work} & \textbf{System scope} & \textbf{Jointly optimized variables} & \textbf{Position-related optimization} \\
\hline
\cite{ren2023transmission} & Active-RIS-assisted SWIPT with fixed antennas & Information/energy beamforming and active-RIS coefficients & No antenna position optimization \\
\cite{zhou2025fluid} & FAS-assisted SWIPT without RIS & Beamforming and BS/IR/ER antenna positions & Closed-form curvature bounds for updating the BS, IR, and ER positions \\
\cite{yao2025fas} & Rate-only FAS-ARIS communication & Beamforming, BS antenna positions, and ARIS coefficients & Hessian bounds for updating the BS positions, with joint ARIS optimization \\
This work & FAS-ARIS-assisted SWIPT & Beamforming, ARIS coefficients, and BS/IR/ER antenna positions & Closed-form Hessian spectral norm bounds for BS, IR, and ER position updates under joint rate, EH, ARIS noise, and output power coupling \\
\hline
\end{tabular}
\end{table*}

\textcolor{black}{Information transmission and energy harvesting share the transmit beamformer and ARIS coefficients, but optimizing the IR rate alone need not satisfy the ER's harvested power requirement. Antenna repositioning changes the effective channels and may require readjusting the beamformer and ARIS coefficients. Repositioning a BS antenna changes the direct links and ARIS incident signal, affecting harvested power and surface output power. Repositioning the IR antenna changes useful signal and amplified noise terms, whereas repositioning the ER antenna changes harvested power without directly affecting IR rate with other variables fixed.}

\textcolor{black}{Antenna positions enter complex exponential channel responses, making the signal and power functions nonconvex. BS updates need lower approximations for useful signal and harvested power, but an upper approximation for ARIS output power. IR updates must account for both useful signal and amplified noise, rather than maximizing received signal power alone. The ARIS coefficient subproblem also contains a fractional objective and a rank-one condition after matrix lifting.}

\textcolor{black}{To address these dependencies, we develop an alternating optimization (AO) approach with the following contributions.}
\begin{itemize}
\item \textcolor{black}{We jointly optimize transmit beamforming, ARIS coefficients, and BS, IR, and ER antenna positions to maximize the IR rate under a minimum harvested power requirement. The formulation retains BS transmit power and ARIS output power budgets, antenna position constraints, and position-dependent direct and cascaded links. Amplified noise degrades IR reception but contributes to ER harvested power and consumes the ARIS output power budget.}
\item \textcolor{black}{We derive closed-form Hessian spectral norm bounds for the position-dependent signal, amplified noise, and harvested power functions in the BS, IR, and ER updates. Combined with ARIS output power majorization in BS updates, these bounds generate conservative quadratic surrogates and tractable convex position updates. The surrogates match function values and gradients at expansion points, while avoiding numerical Hessian norm estimation and repeated curvature tuning. Semidefinite relaxation handles beamforming, while fractional programming and sequential rank-one constraint relaxation address the ARIS block. Accepted updates satisfy the original constraints without decreasing the IR rate.}
\item \textcolor{black}{In the tested configurations, position optimization provides larger relative gains over fixed-position ARIS when fewer BS antennas or ARIS elements are available. Under the adopted surface power accounting, the largest observed relative gain over the budget-matched passive benchmark occurs at low BS transmit powers. Varying the EH requirement characterizes numerically achievable rate and harvested power operating points within the considered model.}
\end{itemize}

\begin{figure}
\centering
\includegraphics[width=0.65\linewidth]{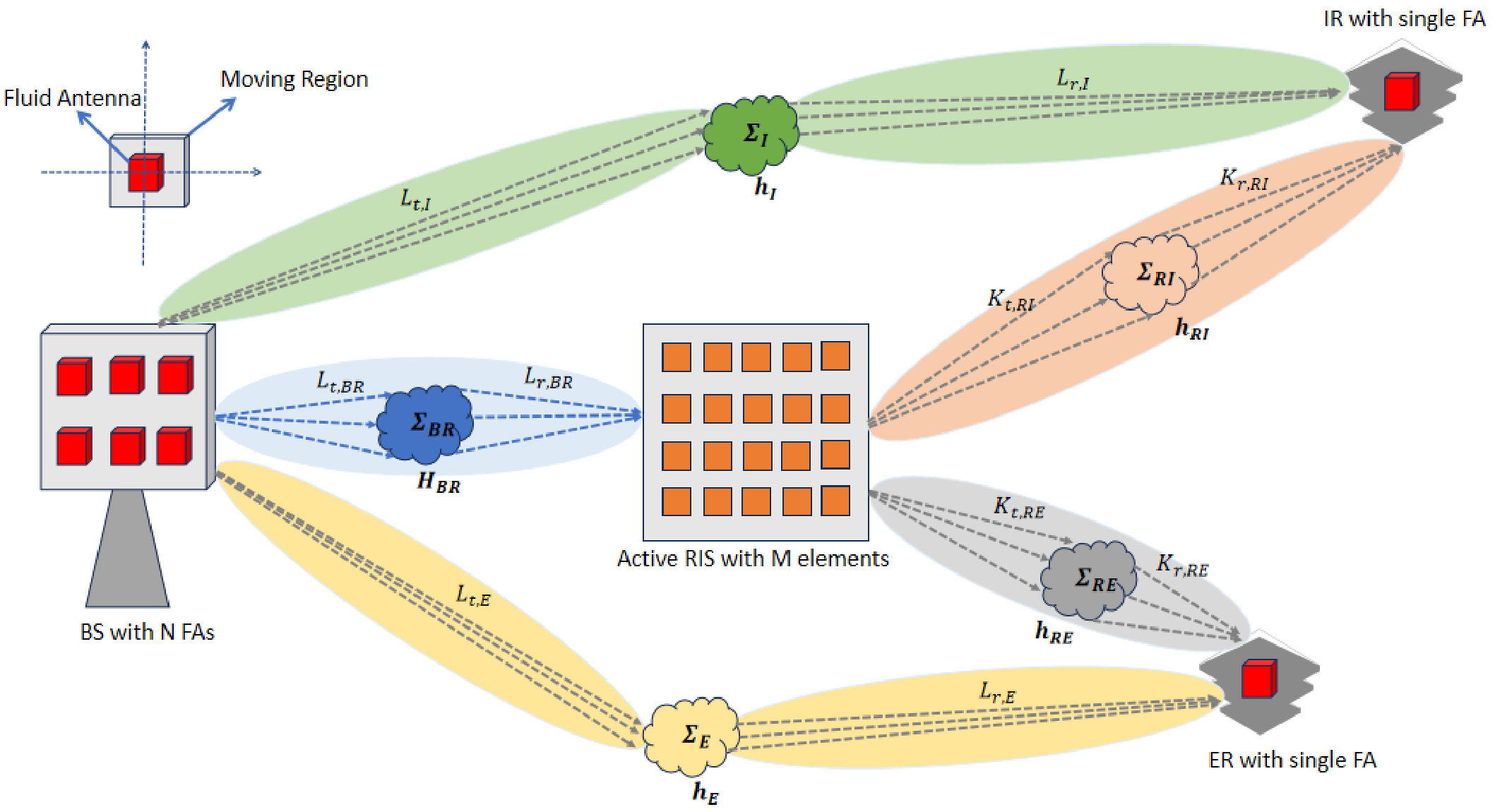}
\caption{The system model of the FAS-ARIS-SWIPT system.}\label{fig:system_model}
\vspace{-6mm}
\end{figure}

\vspace{-2mm}
\section{System Model and Problem Formulation}
\subsection{System Model}
 As depicted in Fig.~\ref{fig:system_model}, We consider a FAS-ARIS-SWIPT system consisting of a BS equipped with $N$ fluid antennas, an ARIS with $M$ reflecting elements, an IR, and an ER. Both the IR and ER are equipped with a single fluid antenna. Each fluid antenna is connected to an RF chain, and can be flexibly positioned within a designated region, denoted by $\mathcal{O}_t$ at the BS, $\mathcal{Z}_{I}$ at the IR, and $\mathcal{Z}_{E}$ at the ER. Using a two-dimensional Cartesian coordinate system, the position of the $n$-th fluid antenna at the BS is represented by $\mathbf{p}_n=[\mathit{x_n},\mathit{y_n}]^\mathrm{T}$, where $\mathit{n}\in \mathcal{N}=\left\{1,\dots,N\right\}$. The positions of all fluid antennas at the BS are compactly represented by the matrix $\mathbf{\overline{p}}=[\mathbf{p}_1,\mathbf{p}_2,\dots,\mathbf{p}_N]\in\mathbb{R}^{2\times N}$. Similarly, the FAS positions at the IR and ER are denoted as $\mathbf{q}_i=[\mathit{x_i},\mathit{y_i}]^\mathrm{T}$, $i\in\left\lbrace {\rm I},{\rm E}\right\rbrace $. \textcolor{black}{All FAS positions are continuous within their regions, not restricted to a finite grid.}\textcolor{black}{\footnote{\textcolor{black}{Future work could extend the continuous position framework to examine the tradeoff between achievable rate gains and practical reconfiguration costs. Such studies could jointly consider movement speed, repositioning delay, mechanical energy consumption, and CSI acquisition overhead in relation to the channel coherence time. Tracking errors and position quantization could also be incorporated to assess their effects on the rate and harvested power.}}}

The ARIS is characterized by a diagonal reflection matrix $\mathbf{U} = \mathrm{diag}\left(u_1,u_2,\cdots,u_M \right)\in\mathbb{C}^{M \times M}$, where the $m$-th diagonal element is $u_m=\alpha_{m}\exp(j\theta_{m})$ for $m\in\mathcal{M}=\{1,\cdots,M\}$, where $\textcolor{black}{\alpha_m\geq 0}$ and $\theta_m\in[0,2\pi]$ represent the amplitude and phase shift of the $m$-th reflecting element, respectively. The position of the $m$-th ARIS element is denoted by $\mathbf{r}_m=[x_m,y_m]^\mathrm{T}$, and the positions of all elements are represented by $\mathbf{\overline{r}}=[\mathbf{r}_1,\mathbf{r}_2,\cdots,\mathbf{r}_M]\in\mathbb{R}^{2\times M}$.

In the downlink transmission, the transmit signal vector from the BS can be written as
\begin{align}\label{0011}
\mathbf{x}=\mathbf{v}s\in\mathbb{C}^{N\times 1},
\end{align}
where $\mathbf{v}\in\mathbb{C}^{N\times 1}$ is the transmit beamforming vector, and $s \sim \mathcal{CN}(0,1)$ is the transmitted data symbol.

Denote the BS-to-ARIS, BS-to-IR/ER, and ARIS-to-IR/ER channel matrices as $\mathbf{H}_{\text{BR}}\in\mathbb{C}^{M\times N}$, $\mathbf{h}_{\text{I}},\mathbf{h}_{\text{E}}\in\mathbb{C}^{1\times N}$, and $\mathbf{h}_{\text{RI}},\mathbf{h}_{\text{RE}}\in\mathbb{C}^{1\times M}$, respectively. Then the received signal at the IR is expressed as
\begin{align}
y=\mathbf{h}_\text{I}\mathbf{x}+\mathbf{h}_\text{RI}\mathbf{U}(\mathbf{H}_\text{BR}\mathbf{x}+\mathbf{n}_\text{R})+n_\text{I},
\end{align}
where $\mathbf{n}_{\text{R}}\sim\mathcal{CN}(\mathbf{0},\sigma^2_R\mathbf{I}_M)$ and $n_{\text{I}}\sim\mathcal{CN}(0,\sigma^2_{\text{I}})$ denote the additive white Gaussian noise (AWGN) introduced by the active amplification circuitry at the ARIS and the receiver front-end at the IR, respectively.

\vspace{-2mm}
\subsection{Channel Model}
\textcolor{black}{We adopt a radiative far-field model, for which path angles are approximately position-invariant and antenna displacement primarily changes phase.}

{\em BS Transmit Response}---The path length difference at the $n$-th BS fluid antenna is $\omega_{t,i}^{k}(\mathbf{p}_n) = x_{n}\sin\theta_{t,i}^{k} \cos\varphi_{t,i}^{k} + y_{n} \cos\theta_{t,i}^{k}$, where $i\in\{\text{I},\text{E},\text{BR}\}$ denotes the BS-to-IR, BS-to-ER, and BS-to-ARIS links, respectively, $\theta_{t,i}^{k}$ and $\varphi_{t,i}^{k}$ are the AoDs for the $k$-th transmit path of link $i$, $\lambda$ is the carrier wavelength, and $L_{t,i}$ is the number of transmit paths for BS link $i$. The transmit array response vector and matrix are
\begin{align}
\mathbf{a}_{i}(\mathbf{p}_n)&= \left [e^{j \frac{2\pi}{\lambda}\omega_{t,i}^1(\mathbf{p}_n)}, \cdots, e^{j \frac{2\pi}{\lambda}\omega_{t,i}^{L_{t,i}}(\mathbf{p}_n)}\right]^T, \label{002}\\
\mathbf{A}_i\mathbf{(\overline{p})} &= \left [\mathbf{a}_{i}(\mathbf{p}_1),\mathbf{a}_{i}(\mathbf{p}_2), \cdots, \mathbf{a}_{i}(\mathbf{p}_N)\right]. \label{003}
\end{align}

{\em ARIS Response}---For the BS-to-ARIS link, the receive path length difference at the $m$-th element is $\omega_{r,\text{BR}}^{k}(\mathbf{r}_m)= x_{m}\sin\theta_{r,\text{BR}}^{k} \cos\varphi_{r,\text{BR}}^{k} + y_{m} \cos\theta_{r,\text{BR}}^{k}$, where $\theta_{r,i}^{k}$ and $\varphi_{r,i}^{k}$ denote the AoAs for the $k$-th receive path of link $i$. As a result, the receive response matrix is given by
\begin{align}
\mathbf{\hat{A}_\text{BR}} (\mathbf{\overline{r}})=\left [\mathbf{\hat{a}_\text{BR}}(\mathbf{r}_1),\mathbf{\hat{a}_\text{BR}}(\mathbf{r}_2), \cdots, \mathbf{\hat{a}_\text{BR}}(\mathbf{r}_M)\right],
\end{align}
where $\mathbf{\hat{a}_\text{BR}}(\mathbf{r}_m)$ follows an analogous construction to \eqref{002}. For the ARIS-to-receiver links, the transmit path length difference is $\rho_{t,i}^{k}(\mathbf{r}_m)= x_{m}\sin\theta_{t,i}^{k} \cos\varphi_{t,i}^{k} + y_{m} \cos\theta_{t,i}^{k}$, where $i\in\{\text{RI},\text{RE}\}$ and $K_{t,i}$ is the number of transmit paths for ARIS link $i$. The transmit response vector and matrix are
\begin{align}
\mathbf{b}_i(\mathbf{r}_m)&=\left [e^{j \frac{2\pi}{\lambda}\rho_{t,i}^{1}(\mathbf{r}_m)},\cdots,e^{j \frac{2\pi}{\lambda}\rho_{t,i}^{K_{t,i}}(\mathbf{r}_m)}\right]^T, \\
\mathbf{B}_i (\mathbf{\overline{r}})&=\left [\mathbf{b}_i(\mathbf{r}_1),\mathbf{b}_i(\mathbf{r}_2), \cdots, \mathbf{b}_i(\mathbf{r}_M)\right].
\end{align}

{\em Receiver Response}---At the IR/ER, the receive path length difference for direct BS links is $\omega_{r,i}^{k}(\mathbf{q}_i) = x_{i}\sin\theta_{r,i}^{k} \cos\varphi_{r,i}^{k} + y_{i} \cos\theta_{r,i}^{k}$, where $i\in\{\text{I},\text{E}\}$, and for ARIS-assisted links is $\rho_{r,i}^{k}(\mathbf{q}_i) = x_{i}\sin\theta_{r,i}^{k} \cos\varphi_{r,i}^{k} + y_{i} \cos\theta_{r,i}^{k}$, where $i\in\{\text{RI},\text{RE}\}$, $L_{r,i}$ and $K_{r,i}$ denote the number of receive paths for BS links and ARIS links, respectively. The receive response vectors are
\begin{align}
\mathbf{\hat{a}}(\mathbf{q}_i) &= \left [e^{j \frac{2\pi}{\lambda}\omega_{r,i}^{1}(\mathbf{q}_i)},\cdots,e^{j \frac{2\pi}{\lambda}\omega_{r,i}^{L_{r,i}}(\mathbf{q}_i)}\right]^T,   \\
\mathbf{\hat{b}}_i(\mathbf{q}_i) &= \left [e^{j \frac{2\pi}{\lambda}\rho_{r,i}^{1}(\mathbf{q}_i)},\cdots,e^{j \frac{2\pi}{\lambda}\rho_{r,i}^{K_{r,i}}(\mathbf{q}_i)}\right]^T.
\end{align}

{\em Channel Matrices}---Incorporating the path response matrices $\bm{\Sigma}_i$ that capture the complex-valued channel gains, the channel matrices are formulated as
\begin{align}
\mathbf{H}_\text{BR}&=\mathbf{\hat{A}}_\text{BR}^H\mathbf{(\overline{r})}\bm{\Sigma}_\text{BR}\mathbf{A}_\text{BR}\mathbf{(\overline{p})}\in\mathbb{C}^{M\times N},\label{006a} \\
\mathbf{h}_\text{RI}&=\mathbf{\hat{b}}_\text{RI}^H(\mathbf{q}_\text{I}){\mathbf{\Sigma}}_\text{RI}\mathbf{B}_\text{RI}\mathbf{(\overline{r})}\in\mathbb{C}^{1\times M}, \label{006b}\\
\mathbf{h}_\text{RE}&=\mathbf{\hat{b}}_\text{RE}^H(\mathbf{q}_\text{E})\bm{\Sigma}_\text{RE}\mathbf{B}_\text{RE}\mathbf{(\overline{r})}\in\mathbb{C}^{1\times M},\label{006c}\\
\mathbf{h}_\text{E}&=\mathbf{\hat{a}}^H(\mathbf{q}_\text{E})\bm{\Sigma}_\text{E}\mathbf{A}_\text{E}\mathbf{(\overline{p})}\in\mathbb{C}^{1\times N},\label{006d}\\
\mathbf{h}_\text{I}&=\mathbf{\hat{a}}^H(\mathbf{q}_\text{I})\bm{\Sigma}_\text{I}\mathbf{A}_\text{I}\mathbf{(\overline{p})}\in\mathbb{C}^{1\times N}.\label{006e}
\end{align}

\vspace{-2mm}
\subsection{Problem Formulation}
\textcolor{black}{Using the stated distributions and the mutual independence of $s$, $\mathbf n_{\mathrm R}$, and $n_{\mathrm I}$, we evaluate the signal and noise powers by taking expectations. The achievable rate is then given by}
\begin{align}
R &= \log_2\left(1 + \frac{\left|(\mathbf{h}_{\text{I}} +
\mathbf{h}_{\text{RI}}\mathbf{U}\mathbf{H}_{\text{BR}})
\mathbf{v}\right|^2}{\sigma_{\text{R}}^2\|\mathbf{h}_{\text{RI}}\mathbf{U}\|^2 + \sigma_{\text{I}}^2}\right).
\end{align}
\textcolor{black}{The ARIS output power, including the amplified signal and noise powers, is given by}
\begin{align}\label{009}
\mathbb{E}\{\|\mathbf{U}\left(\mathbf{H}_\text{BR}\mathbf{x}+\mathbf{n}_\text{R}\right)\|_2^2\}= \|\mathbf{U}\mathbf{H}_\text{BR}\mathbf{v}\|_2^2+\sigma_\text{R}^2\|\mathbf{U}\|^2_F.
\end{align}
\textcolor{black}{With local thermal noise neglected at the ER, the harvested power under the linear energy harvesting model is given by~\cite{ren2023transmission,zhou2025fluid}}
\begin{align}
Q = \tau \left( \mathrm{Tr}(\mathbf{h}_{\text{t}}\mathbf{V}\mathbf{h}_{\text{t}}^H) + \sigma_{\text{R}}^2 \mathrm{Tr}(\mathbf{h}_{\text{RE}}\mathbf{U}\mathbf{U}^H\mathbf{h}_{\text{RE}}^H) \right),
\end{align}
\textcolor{black}{Here, $Q$ denotes the gross harvested power at the ER, before deducting any ER-side FAS reconfiguration overhead supplied by the harvested energy.} \textcolor{black}{The parameter $\tau\in(0,1]$ is the constant energy conversion efficiency under the adopted linear energy-harvesting model.} The matrix $\mathbf{V} = \mathbf{v}\mathbf{v}^H$ is the beamforming matrix, and $\mathbf{h}_{\text{t}} = \mathbf{h}_{\text{E}} + \mathbf{h}_{\text{RE}}\mathbf{U}\mathbf{H}_{\text{BR}}$ represents the effective channel from the BS to the ER, comprising both the direct link and the ARIS-aided relay link.

\textcolor{black}{The resulting optimization problem is expressed as}
\begin{subequations}\label{010}
\begin{align}
\max\limits_{\mathbf{\overline{p}},\mathbf{v},\mathbf{U},\mathbf{q}_i} \quad &R \label{010a}\\
\mathrm{s.t.} \quad \ &\mathbf{\overline{p}} \in \mathcal{O}_t, \label{010b}\\
&\mathbf{q}_i\in \mathcal{Z}_{i},~i\in\left \{ I,E \right \}, \label{010c}\\
&\|\mathbf{p}_n-\mathbf{p}_s\|_2\geq D,~n,s\in\mathcal{N},~n\neq s, \label{010d}\\
&\mathrm{Tr}(\mathbf{V})\leq P_0, \label{010e}\\
&\textcolor{black}{\mathrm{Tr}(\mathbf{U}\mathbf{H}_{\mathrm{BR}}\mathbf{V}\mathbf{H}_{\mathrm{BR}}^H\mathbf{U}^H)+\sigma_{\mathrm{R}}^2\|\mathbf{U}\|_F^2\leq P_1,}\label{010f} \\
&Q\ge\bar{Q},\label{010g} \\
&\mathrm{rank}(\mathbf{V})=1,\label{010h}
\end{align}
\end{subequations}
\textcolor{black}{Here, $D$ denotes the minimum spacing between BS antennas.} \textcolor{black}{The parameters $P_0$ and $P_1$ are the BS transmit power and ARIS output power budgets, respectively. The latter includes amplified signal and noise powers.} \textcolor{black}{The parameter $\bar{Q}$ specifies the minimum harvested power requirement.} \textcolor{black}{The formulation adopts linear ARIS amplification without separate limits on individual element gains or output powers.}\textcolor{black}{\footnote{\textcolor{black}{Practical active-RIS elements are subject to hardware-dependent gain and output power limits associated with amplifier stability and dynamic range. The joint RF optimization does not capture amplifier saturation, gain-dependent amplifier noise figures, nonideal amplifier efficiency, or finite amplitude and phase resolution. Incorporating these hardware effects into the joint design is a worthwhile direction for future research.}}} \textcolor{black}{FAS reconfiguration energy depends on the hardware implementation and is not included in the present formulation.}

\textcolor{black}{The shared beamformer and ARIS coefficients couple the IR rate, harvested power, and ARIS output power. Amplified noise enters the IR SINR denominator, contributes to harvested power, and consumes the ARIS output power budget. Complex exponential channel responses make the position subproblems nonconvex. Conservative lower bounds enforce the EH requirement, while upper bounds enforce the ARIS output power constraint in BS position updates. BS antenna spacing is enforced using separate affine inner approximations.}

\vspace{-2mm}
\section{Proposed Algorithm}

To address Problem~\eqref{010}, we develop an AO algorithm that alternately updates transmit beamforming, ARIS coefficients, and antenna positions. SDR handles beamforming, while FP and SRCR address the fractional objective and the lifted matrix's rank-one constraint in the ARIS coefficient subproblem, respectively. SCA uses closed-form Hessian bounds to construct conservative quadratic surrogates for position updates. Candidate updates are accepted only if they satisfy the original constraints and do not decrease the achievable IR rate.

\subsection{Transmit Beamforming Optimization}\label{ssec:txBF}
{\color{black}
With the FAS positions $\overline{\mathbf{p}}$, $\mathbf{q}_I$, $\mathbf{q}_E$ and the ARIS coefficient matrix $\mathbf{U}$ fixed, we use $\mathbf{V}=\mathbf{v}\mathbf{v}^H$ to reformulate Problem~\eqref{010} as
\begin{align}\label{013}
\max\limits_{\mathbf{V}\succeq\mathbf{0}}\quad &
\frac{(\mathbf{h}_{\mathrm{I}}+\mathbf{h}_{\mathrm{RI}}\mathbf{U}\mathbf{H}_{\mathrm{BR}})
\mathbf{V}(\mathbf{h}_{\mathrm{I}}+\mathbf{h}_{\mathrm{RI}}\mathbf{U}\mathbf{H}_{\mathrm{BR}})^H}
{\sigma_{\mathrm{R}}^2\|\mathbf{h}_{\mathrm{RI}}\mathbf{U}\|^2+\sigma_{\mathrm{I}}^2}
\nonumber\\[-1mm]
\mathrm{s.t.}\quad &\eqref{010e},\eqref{010f},\eqref{010g},\eqref{010h}.
\end{align}

{\color{black}
Dropping the rank-one constraint \eqref{010h} yields an SDP solved using CVX. For a valid SDR solution $\mathbf{V}^{\star}$ with nonzero trace, define
\begin{equation}\label{eq:rho_v}
\rho_V=\frac{\lambda_{\max}\!\left((\mathbf{V}^{\star}+\mathbf{V}^{\star H})/2\right)}
{\operatorname{Re}\!\left\{\operatorname{Tr}(\mathbf{V}^{\star})\right\}},
\end{equation}
where $\lambda_{\max}$ denotes the largest eigenvalue. Numerical rank one is declared when $1-\rho_V\leq10^{-6}$.

For a numerically rank-one solution, the principal eigenpair $(\lambda_1,\mathbf{u}_1)$ gives $\mathbf{v}_{\mathrm{rec}}=\sqrt{\lambda_1}\mathbf{u}_1$. If this candidate is infeasible or the solution has higher rank, we test the deterministic candidate
\[
\mathbf{v}_{\mathrm{det}}=
\left(\boldsymbol{\upsilon}\mathbf{V}^{\star}\boldsymbol{\upsilon}^{H}\right)^{-1/2}
\mathbf{V}^{\star}\boldsymbol{\upsilon}^{H},
\]
where $\boldsymbol{\upsilon}=\mathbf{h}_{\mathrm{I}}+\mathbf{h}_{\mathrm{RI}}\mathbf{U}\mathbf{H}_{\mathrm{BR}}$ and $\boldsymbol{\upsilon}\mathbf{V}^{\star}\boldsymbol{\upsilon}^{H}>0$. If deterministic recovery fails, at most 500 independent Gaussian directions $\mathbf{d}_{\ell}=\mathbf{L}\mathbf{z}_{\ell}$ are generated, with $\mathbf{V}^{\star}=\mathbf{L}\mathbf{L}^H$ and $\mathbf{z}_{\ell}\sim\mathcal{CN}(\mathbf{0},\mathbf{I})$. The ER channel direction $\mathbf{h}_{\mathrm{t}}^H$ is included as an additional deterministic fallback.

Fallback directions are scaled by the largest factor permitted by \eqref{010e} and \eqref{010f}. All candidates are checked against the original constraints, including ARIS noise in output and harvested power, within numerical tolerance. We retain the highest-rate feasible fallback candidate; recovery fails if none is feasible. Recovery follows every beamforming SDR solve, including final refitting. Subsequent AO updates use
\begin{equation}\label{eq:V_rec}
\mathbf{V}_{\mathrm{rec}}=
\mathbf{v}_{\mathrm{rec}}\mathbf{v}_{\mathrm{rec}}^{H},
\end{equation}
denoted by $\mathbf{V}$ hereafter.

Rates are averaged over independent channel realizations, not candidate beamformers. At identical positions and ARIS coefficients, $R_{\mathrm{SDR}}$ and $R_{\mathrm{rec}}$ use $\mathbf{V}^{\star}$ and $\mathbf{V}_{\mathrm{rec}}$, respectively. We report $R_{\mathrm{rec}}$ and use $R_{\mathrm{SDR}}$ only as a fixed-subproblem reference, not a global upper bound for the original joint problem.
}
}

\vspace{-2mm}
\subsection{Optimization of BS FAS Positions}\label{ssec:FAS}
Given $\mathbf{V}$ and $\mathbf{U}$, our objective is to optimize the positions of the FAS at the BS and continue to use the AO algorithm for iteration. Due to the monotonicity of the logarithmic function, the rate maximization problem is equivalent to maximizing the received signal power. Thus, we have
\begin{subequations}\label{014}
\begin{align}
\max\limits_{\mathbf{\overline{p}}}&\quad (\mathbf{h}_\text{I}+\mathbf{h}_{\text{RI}}\mathbf{U}\mathbf{H}_{\text{BR}})\mathbf{V}(\mathbf{h}_\text{I}+\mathbf{h}_{\text{RI}}\mathbf{U}\mathbf{H}_{\text{BR}})^{H}\label{014a}\\
\mathrm{s.t.}&\ \eqref{010b}, \eqref{010d},\eqref{010f},\eqref{010g}.
\end{align}
\end{subequations}

To clearly show the dependence on the positions of the FAS at the BS, the objective function \eqref{014a} can be rewritten as
\begin{align}
&\left(\bm{\zeta}^H\mathbf{A}_\text{BR}\mathbf{(\overline{p})} +\bm{\epsilon}^H\mathbf{A}_\text{I}\mathbf{(\overline{p})}\right)\mathbf{V}\left(\mathbf{A}_\text{BR}^H\mathbf{(\overline{p})}\bm{\zeta}+\mathbf{A}_\text{I}^H\mathbf{(\overline{p})}\bm{\epsilon}\right),
\end{align}
where $\bm{\zeta}^H$ = $\mathbf{h}_{\text{RI}}\mathbf{U}\mathbf{\hat{A}}_\text{BR}^H\mathbf{(\overline{r})}\bm{\Sigma}_\text{BR}$ and $\bm{\epsilon}^H=\mathbf{\hat{a}}^H(\mathbf{q}_\text{I})\mathbf{\Sigma}_\text{I}$ are invariant to $\overline{\mathbf{p}}$.  By expanding the above expression with respect to the $n$-th antenna position $\mathbf{p}_n$, we obtain
\begin{align}
\left [ \mathbf{V}  \right ] _{n,n}\left | \nu_n  \right |^2 +2\Re\left \{ {a } \nu _n \right \}+{b},\label{015}
\end{align}
where
\begin{align}
\nu_n &= \bm{\zeta}^H \mathbf{a}_{\text{BR}}(\mathbf{p}_n) + \bm{\epsilon}^H \mathbf{a}_{\text{I}}(\mathbf{p}_n) \\
{a}& =\sum_{l\ne n}^{N} \left [ \mathbf{V}  \right ] _{n,l}\nu_l^* \\
{b} &=\sum_{l\ne n}^{N}
\left ( \left  [ \mathbf{V}  \right ]_{l,l} \left | \nu _l \right | ^2+2\sum_{j= 1\atop j\ne n}^{l-1}
\Re\left \{ \left [ \mathbf{V}  \right ] _{l,j}\nu _l\nu _j^* \right \}  \right ).
\end{align}
\textcolor{black}{For any nonzero complex scalar $c$, we adopt the convention}
\begingroup
\color{black}
\begin{equation}\label{eq:complex_phase_convention}
c=|c|e^{j\angle c},\qquad \angle c\in(-\pi,\pi].
\end{equation}
\endgroup
\textcolor{black}{In particular, we write}
\begingroup
\color{black}
\begin{equation}\label{eq:coefficient_polar_forms}
\zeta_s=|\zeta_s|e^{j\phi_{\zeta,s}},\quad
\epsilon_s=|\epsilon_s|e^{j\phi_{\epsilon,s}},\quad
a=|a|e^{j\phi_a},
\end{equation}
\endgroup
\textcolor{black}{where}
\begingroup
\color{black}
\begin{equation}\label{eq:coefficient_phase_definitions}
\phi_{\zeta,s}\triangleq\angle\zeta_s,\quad
\phi_{\epsilon,s}\triangleq\angle\epsilon_s,\quad
\phi_a\triangleq\angle a.
\end{equation}
\endgroup
\textcolor{black}{Substituting {\hypersetup{linkcolor=red}\eqref{eq:coefficient_polar_forms}} into the definition of $\nu_n$ yields}
\begingroup
\color{black}
\begin{equation}\label{eq:nu_phase_expansion}
\nu_n=\sum_{s=1}^{L_{t,\mathrm{BR}}}|\zeta_s|e^{j(\psi_{\zeta,s}-\phi_{\zeta,s})}
+\sum_{s=1}^{L_{t,\mathrm I}}|\epsilon_s|e^{j(\psi_{\epsilon,s}-\phi_{\epsilon,s})}.
\end{equation}
\endgroup

Since both $a$ and $b$ are independent of the antenna position $\mathbf{p}_n$ and can be regarded as constants, we define
\begin{align}
&f(\mathbf{p}_{n}) = [\mathbf{V}]_{n,n}|\nu_n|^2 + 2\Re\{a\nu_n\} \nonumber \\
&= [\mathbf{V}]_{n,n} \bigg( \sum_{s=1}^{L_{t,\text{BR}}} \sum_{l=1}^{L_{t,\text{BR}}} |\zeta_s||\zeta_l| \cos(\Delta\psi_{\zeta,sl} + \angle(\zeta_s\zeta_l^*)) \nonumber \\
&+ \sum_{s=1}^{L_{t,\text{I}}} \sum_{l=1}^{L_{t,\text{I}}} |\epsilon_s||\epsilon_l| \cos(\Delta\psi_{\epsilon,sl} + \angle(\epsilon_s\epsilon_l^*)) \nonumber \\
&+ 2\sum_{s=1}^{L_{t,\text{BR}}} \sum_{l=1}^{L_{t,\text{I}}} |\zeta_s||\epsilon_l| \cos(\Delta\psi_{\zeta\epsilon,sl} + \angle(\zeta_s\epsilon_l^*)) \bigg) \nonumber \\
&+ 2|a| \bigg( \sum_{s=1}^{L_{t,\text{BR}}} |\zeta_s| \textcolor{black}{\cos(\psi_{\zeta,s} + \phi_a - \phi_{\zeta,s})} \nonumber \\
&\qquad\quad + \sum_{s=1}^{L_{t,\text{I}}} |\epsilon_s| \textcolor{black}{\cos(\psi_{\epsilon,s} + \phi_a - \phi_{\epsilon,s})} \bigg),\label{eq:f_scalar_expansion}
\end{align}
where
\begin{align}
&\psi_{\zeta,s} = \frac{2\pi}{\lambda}\omega_{t,\text{BR}}^s(\mathbf{p}_n)
\quad\psi_{\epsilon,s} = \frac{2\pi}{\lambda}\omega_{t,\text{I}}^s(\mathbf{p}_n)\\
&\Delta\psi_{\zeta,sl} = \psi_{\zeta,l} - \psi_{\zeta,s}
\quad\Delta\psi_{\epsilon,sl} = \psi_{\epsilon,l} - \psi_{\epsilon,s}\\
&\Delta\psi_{\zeta\epsilon,sl} = \psi_{\epsilon,l} - \psi_{\zeta,s}.
\end{align}
However, due to the exponential terms in the array response vector with respect to $\mathbf{p}_n$, $f(\mathbf{p}_{n})$ is neither convex nor concave. To address this, we apply SCA by using a second-order Taylor expansion to construct a concave lower bound of $f(\mathbf{p}_{n})$ at the given local point $\mathbf{p}_{n}^{(i)}$. The gradient $\nabla f(\mathbf{p}_n)$ and Hessian $\nabla^2 f(\mathbf{p}_n)$ are derived in Appendix~\ref{appendix:gradient_f}, and the closed-form upper bound $\kappa_n$ on the spectral norm of the Hessian is derived in Appendix~\ref{appendix:kappa}. By iteratively maximizing this concave surrogate function, the original non-convex function can be effectively approximated as
\begin{align}
f\left(\mathbf{p}_{n}\right) &\geq
 -\frac{\kappa_{n}}{2} \mathbf{p}_{n}^{T} \mathbf{p}_{n}+\left(\nabla f\left(\mathbf{p}_{n}^{(i)}\right)+\kappa_{n} \mathbf{p}^{(i)}_{n}\right)^{T} \mathbf{p}_{n} \notag\\
& +\underbrace{f\left(\mathbf{p}_{n}^{(i)}\right)-\frac{\kappa_{n}}{2}\left(\mathbf{p}_{n}^{(i)}\right)^{T}\left(\mathbf{p}_{n}^{(i)}\right)-\nabla f\left(\mathbf{p}_{n}^{(i)}\right)^{T} \mathbf{p}_{n}^{(i)}}_{\text {constant }}.
\end{align}
Next, we address the non-convex constraint \eqref{010g}. \textcolor{black}{The harvested power constraint expands as}
\begin{align}
&(\mathbf{h}_\text{E}+\mathbf{h}_{\text{RE}}\mathbf{U}\mathbf{H}_{\text{BR}})\mathbf{V}(\mathbf{h}_\text{E}+\mathbf{h}_{\text{RE}}\mathbf{U}\mathbf{H}_{\text{BR}})^{H}\notag\\
=&\left(\bar{\bm{\zeta}}^H\mathbf{A}_\text{BR}\mathbf{(\overline{p})} +\bar{\bm{\epsilon}}^H\mathbf{A}_\text{E}\mathbf{(\overline{p})}\right)\mathbf{V}\left(\mathbf{A}_\text{BR}^H\mathbf{(\overline{p})}\bar{\bm{\zeta}}+\mathbf{A}_\text{E}^H\mathbf{(\overline{p})}\bar{\bm{\epsilon}}\right),
\end{align}
in which $\bar{\bm{\zeta}}^H = \mathbf{h}_{\text{RE}}\mathbf{U}\mathbf{\hat{A}}_\text{BR}^H\mathbf{(\overline{r})}\bm{\Sigma}_\text{BR}$ and $\bar{\bm{\epsilon}}^H = \mathbf{\hat{a}}^H(\mathbf{q}_\text{E})\bm{\Sigma}_\text{E}$ are both invariant to $\overline{\mathbf{p}}$.

Note that the above expression has a similar structure to the objective function. Following the same procedure, we define
\begin{align}
\bar{f}(\mathbf{p}_{n}) = \left [ \mathbf{V}  \right ] _{n,n}\left | \mathbf{\bar{\nu}}_n  \right |^2 +2\Re \left \{ \bar{a}\bar{\nu}_n \right \}+\bar{b}.
\end{align}

Similarly, $\bar{f}(\mathbf{p}_{n})$ is neither convex nor concave with respect to $\mathbf{p}_n$. By applying the same SCA algorithm, a concave lower bound of $\bar{f}(\mathbf{p}_{n})$ can be constructed as
\begin{align}
\bar{f}\left(\mathbf{p}_{n}\right) &\geq  \bar{f}\left(\mathbf{p}_{n}^{(i)}\right)+\nabla \bar{f}\left(\mathbf{p}_{n}^{(i)}\right)^{T}\left(\mathbf{p}_{n}-\mathbf{p}_{n}^{(i)}\right) \nonumber \\
& -\frac{\bar{\kappa}_{n}}{2}\left(\mathbf{p}_{n}-\mathbf{p}_{n}^{(i)}\right)^{T}\left(\mathbf{p}_{n}-\mathbf{p}_{n}^{(i)}\right) \triangleq \hat{Q}\left(\mathbf{p}_{n}\right).
\end{align}

Regarding the ARIS power constraint, by exploiting the trace property and expanding with respect to the FAS positions, the expression can be reformulated as
\begin{align}\label{019}
\mathrm{Tr}\left(\mathbf{U}\mathbf{H}_\text{BR}\mathbf{V}\mathbf{H}_\text{BR}^H\mathbf{U}^H\right)
&=\mathrm{Tr}\left(\mathbf{H}_\text{BR}^H\mathbf{U}^H\mathbf{U}\mathbf{H}_\text{BR}\mathbf{V}\right) \nonumber \\
&=\underbrace{\mathrm{Tr}\left(\mathbf{A}_\text{BR}\mathbf{(\overline{p})} \mathbf{V}\mathbf{A}_\text{BR}\mathbf{(\overline{p})}^H \bm{\Psi} \right)}_{\widetilde{f}(\mathbf{p}_n)},
\end{align}
where $\bm{\Psi}=\bm{\Sigma}^H_\text{BR}\mathbf{\hat{A}}_\text{BR}\mathbf{(\overline{r})}\mathbf{U}^H\mathbf{U}\mathbf{\hat{A}}_\text{BR}^H\mathbf{(\overline{r})}\bm{\Sigma}_{\text{BR}}$. To optimize the position of the $n$-th fluid antenna, following a similar approach as in \eqref{015}, \eqref{019} can be expressed as
\begin{align}
\widetilde{f}(\mathbf{p}_n)&=\mathbf{a}^H_\text{BR}(\mathbf{p}_n)\mathbf{\widetilde{\Psi}}\mathbf{a}_\text{BR}(\mathbf{p}_n)+2\Re \left \{ \mathbf{a}^H_\text{BR} (\mathbf{p}_n)\bm{\Psi}\bm{\vartheta}\right \}
+c 	\label{016} \\
\bm{\vartheta} &= \sum_{l\ne n}^{N} \textcolor{black}{[\mathbf{V}]_{l,n}}\mathbf{a}_\text{BR}(\mathbf{p}_l) \\
c& = \sum_{l\ne n}^{N}\sum_{j\ne n}^{N} [\mathbf{V}]_{l,j}\textcolor{black}{\mathbf{a}^H_\text{BR}(\mathbf{p}_j)}\bm{\Psi}\textcolor{black}{\mathbf{a}_\text{BR}(\mathbf{p}_l)}.
\end{align}
To handle the non-convex quadratic term $ \mathbf{a}^H_\text{BR}(\mathbf{p}_n)\mathbf{\widetilde{\Psi}}\mathbf{a}_\text{BR}(\mathbf{p}_n)$, we employ the majorization-minimization algorithm~\cite{sun2017mm} to construct a tractable upper bound. Since $\mathbf{\widetilde{\Psi}} = \textcolor{black}{[\mathbf{V}]_{n,n}\bm{\Psi}}$ is positive semidefinite, we introduce a surrogate matrix $\mathbf{\Phi} = \lambda_{\max}(\mathbf{\widetilde{\Psi}})\mathbf{I}_{\textcolor{black}{L_{t,\text{BR}}}}$ satisfying $\mathbf{\Phi} \succeq \mathbf{\widetilde{\Psi}}$. Exploiting the positive semidefiniteness of $\mathbf{\Phi} - \mathbf{\widetilde{\Psi}}$, the following inequality holds for any vectors $\mathbf{a}_\text{BR}(\mathbf{p}_n)$ and $\mathbf{a}_\text{BR}(\mathbf{p}_n^{(i)})$, so that
\begin{align}\label{eq:mm_ineq}
\mathbf{a}^H_\text{BR}(\mathbf{p}_n)\mathbf{\widetilde{\Psi}}\mathbf{a}_\text{BR}(\mathbf{p}_n) &\leq \lambda_{\max}(\mathbf{\widetilde{\Psi}})\textcolor{black}{L_{t,\text{BR}}}\notag\\
&+ 2\Re\left\{\mathbf{a}^H_\text{BR}(\mathbf{p}_n)(\mathbf{\widetilde{\Psi}} - \mathbf{\Phi})\mathbf{a}_\text{BR}(\mathbf{p}_n^{(i)})\right\} \nonumber\\
&+ \mathbf{a}^H_\text{BR}(\mathbf{p}_n^{(i)})(\mathbf{\Phi} - \mathbf{\widetilde{\Psi}})\mathbf{a}_\text{BR}(\mathbf{p}_n^{(i)}).
\end{align}
Substituting this upper bound into $\widetilde{f}(\mathbf{p}_n)$ in \eqref{016} and collecting terms, we obtain
\begin{align}
\widetilde{f}(\mathbf{p}_n) \leq 2\Re\left\{\mathbf{a}^H_\text{BR}(\mathbf{p}_n)\bm{\sigma}\right\} + c + d,
\end{align}
where $\bm{\sigma} = \bm{\Psi}\bm{\vartheta} - (\mathbf{\Phi} - \mathbf{\widetilde{\Psi}})\mathbf{a}_\text{BR}(\mathbf{p}_n^{(i)})$ is a constant vector independent of $\mathbf{p}_n$, and $d = \lambda_{\max}(\mathbf{\widetilde{\Psi}})\textcolor{black}{L_{t,\text{BR}}} + \mathbf{a}^H_\text{BR}(\mathbf{p}_n^{(i)})(\mathbf{\Phi} - \mathbf{\widetilde{\Psi}})\mathbf{a}_\text{BR}(\mathbf{p}_n^{(i)})$ is a scalar constant. \textcolor{black}{The ARIS power constraint can be conservatively approximated by the following inequality, which is affine in the array response vector $\mathbf{a}_\text{BR}(\mathbf{p}_n)$:}
\begin{align}
\underbrace{2\Re\left\{\mathbf{a}^H_\text{BR}(\mathbf{p}_n)\bm{\sigma}\right\}}_{{F}(\mathbf{p}_n)} \leq P_1 - \sigma^2_R\mathrm{Tr}(\mathbf{U}\mathbf{U}^H) - c - d \triangleq \hat{P}_1.
\end{align}
Nevertheless, ${{{F}}(\mathbf{p}_n)}$ is still non-convex and non-concave with respect to $\mathbf{p}_n$. Similarly, we still employ the second-order Taylor formula and seek its upper bound. For this purpose, we introduce a scalar $\widehat{\kappa}_n$, which gives the expression
\begin{align}
{F}(\mathbf{p}_n)\leq
& {F}(\mathbf{p}_n^{(i)})+\nabla {F}(\mathbf{p}_n^{(i)})^T\left(\mathbf{p}_n-\mathbf{p}_n^{(i)} \right) \nonumber\\
&+\frac{\widehat{\kappa}_n}{2}\left(\mathbf{p}_n-\mathbf{p}_n^{(i)}   \right)^T\left(\mathbf{p}_n-\mathbf{p}_n^{(i)}   \right) \triangleq \hat{F}(\mathbf{p}_n),
\end{align}
where
\begin{align}
\nabla{F}(\mathbf{p}_n)&=\left[\frac{\partial {F}(\mathbf{p}_n)}{\partial x^{p}_n},\frac{\partial {F}(\mathbf{p}_n)}{\partial y^{p}_n}  \right]^\text{T}, \\
\frac{\partial {F}(\mathbf{p}_n)}{\partial x^{p}_n}
&=-\frac{4\pi}{\lambda}\sum\limits_{s=1}^{\textcolor{black}{L_{t,\text{BR}}}}|\bm{\sigma}_s|\sin\textcolor{black}{\theta_{t,\text{BR}}^{s}}\cos\textcolor{black}{\varphi_{t,\text{BR}}^{s}}\sin\left(\varpi_s(\mathbf{p}_n)\right), \label{0026a} \\
\frac{\partial {F}(\mathbf{p}_n)}{\partial y^{p}_n}
&=-\frac{4\pi}{\lambda}\sum\limits_{s=1}^{\textcolor{black}{L_{t,\text{BR}}}}|\bm{\sigma}_s|\cos\textcolor{black}{\theta_{t,\text{BR}}^{s}}\sin\left(\varpi_s(\mathbf{p}_n)\right), \label{0026b} \\
\varpi_s(\mathbf{p}_n)&=\frac{2\pi}{\lambda}\textcolor{black}{\omega_{t,\text{BR}}^{s}}(\mathbf{p}_n)-\angle\bm{\sigma}_s, \label{0026d}
\widehat{\kappa}_n=\frac{16\pi^2}{\lambda^2}\sum\limits_{s=1}^{\textcolor{black}{L_{t,\text{BR}}}}|\bm{\sigma}_s|.
\end{align}%
Similar to the derivation of ${\kappa}_n$ in Appendix~\ref{appendix:kappa}, $\widehat{\kappa}_n$ can be derived as a closed-form upper bound on $\left \| \nabla ^2{F}(\mathbf{p}_n) \right \|$.

The minimum spacing constraint \eqref{010d} is non-convex. Using a first-order Taylor expansion at $\mathbf{p}_n^{(i)}$, we obtain the affine lower bound
\begin{align}\label{027}
\|\mathbf{p}_n-\mathbf{p}_v\|_2
\geq \frac{(\mathbf{p}_n^{(i)}-\mathbf{p}_v)^T(\mathbf{p}_n-\mathbf{p}_v)}{\|\mathbf{p}_n^{(i)}-\mathbf{p}_v\|_2}
\triangleq \hat{D}(\mathbf{p}_n).
\end{align}
To summarize, by incorporating all the above convex approximations, the FAS position optimization subproblem becomes
\begin{subequations}\label{028}
\begin{align}
\max\limits_{\mathbf{p}_n} \quad & -\frac{\kappa_{n}}{2} \mathbf{p}_{n}^{T} \mathbf{p}_{n}+\left(\nabla f\left(\mathbf{p}_{n}^{(i)}\right)+\kappa_{n} \mathbf{p}^{(i)}_{n}\right)^{T} \mathbf{p}_{n} \label{028a}\\
\mathrm{s.t.} \quad & \eqref{010b}, \nonumber\\
& \hat{D}(\mathbf{p}_n) \geq D, \quad \forall v \neq n, \label{028c}\\
& \hat{F}(\mathbf{p}_n) \leq \hat{P}_1, \label{028d}\\
& \hat{Q}(\mathbf{p}_n) \geq \frac{\bar{Q}}{\tau}- \sigma_{\text{R}}^2 \mathrm{Tr}(\mathbf{h}_{\text{RE}}\mathbf{U}\mathbf{U}^H\mathbf{h}_{\text{RE}}^H).\label{028e}
\end{align}
\end{subequations}
This is a quadratically constrained quadratic program (QCQP), which can be efficiently solved by CVX.

\vspace{-2mm}
\subsection{Reflection Coefficient Matrix Optimization}\label{ssec:CMO}
For the third sub-problem, we fix the already optimized beamforming $\mathbf{V}$ and antenna positions $\overline{\mathbf{p}}$. The constraints and the objective function can then be rewritten as
\begin{align}\label{031}
\max\limits_{\mathbf{U}} &\frac{|\left( \mathbf{h}_\text{RI}\mathbf{U}\mathbf{H}_\text{BR}+\mathbf{h}_\text{I}\right) \mathbf{v}|^2}{\sigma^{2}_\text{R}\|\mathbf{h}_\text{RI}\mathbf{U}\|^2+\sigma^2_\text{I}} ~ \mathrm{s.t.}~ \eqref{010f}, \eqref{010g}.
\end{align}
\textcolor{black}{Let $\mathbf{u}=[u_1,\ldots,u_M]^T\in\mathbb{C}^{M\times1}$ denote the physical ARIS reflection coefficient vector, with $\mathbf{U}=\mathrm{diag}(\mathbf{u})\in\mathbb{C}^{M\times M}$. The augmented vector $\widetilde{\mathbf{u}}=[\mathbf{u}^{H},1]^T\in\mathbb{C}^{(M+1)\times1}$ contains the conjugates of the physical coefficients in its first $M$ entries. We define the lifted matrix as $\widetilde{\mathbf{U}}=\widetilde{\mathbf{u}}\widetilde{\mathbf{u}}^{H}\in\mathbb{C}^{(M+1)\times(M+1)}$. Under this convention, the channel expressions can be written as}
\begin{align}
\mathbf{h}_\text{RI}\mathbf{U}\mathbf{H}_\text{BR}\mathbf{v}&=\textcolor{black}{\mathbf{u}^{T}} \mathrm{diag}\left( \mathbf{h}_{\text{RI}}\right)\mathbf{H}_{\text{BR}}\mathbf{v}\textcolor{black}{\in\mathbb{C}}, \label{030a} \\
\mathbf{h}_\text{RI}\mathbf{U}&=\textcolor{black}{\mathbf{u}^{T}} \mathrm{diag}\left( \mathbf{h}_{\text{RI}}\right)\textcolor{black}{\in\mathbb{C}^{1\times M}}, \label{030b} \\
\mathbf{U}\mathbf{H}_\text{BR}\mathbf{v}&=\textcolor{black}{\mathrm{diag}\left(\mathbf{H}_{\text{BR}}\mathbf{v}\right)\mathbf{u}\in\mathbb{C}^{M\times1}}.
\label{030c}
\end{align}
This matrix lifting technique expresses the quadratic terms in a unified trace form, facilitating the application of FP methods. Consequently, the problem can be equivalently rewritten as
\begin{subequations}\label{032}
\begin{align}
\max\limits_{\widetilde{\mathbf{U}}\succeq 0} \quad &\frac{\mathrm{Tr}(\mathbf{C}\widetilde{\mathbf{U}})+\mathbf{h}_\text{I}\mathbf{v}\mathbf{v}^H\mathbf{h}_\text{I}^H}{\mathrm{Tr}(\overline{\mathbf{C}}\widetilde{\mathbf{U}})} \label{032a}\\
\mathrm{s.t.} \quad
&\mathrm{Tr}(\widehat{\mathbf{C}}\widetilde{\mathbf{U}})\leq P_1, \label{032b}\\
&\mathrm{Tr}(\textcolor{black}{\widetilde{\mathbf{C}}}\widetilde{\mathbf{U}})+\mathbf{h}_\text{E}\mathbf{v}\mathbf{v}^H\mathbf{h}_\text{E}^H\ge \frac{\bar{Q}}{\tau}, \label{032c}\\
&|\mathrm{diag}(\widetilde{\mathbf{U}})|_{M+1}=1, \label{032d} \\
&\mathrm{rank}(\widetilde{\mathbf{U}})=1, \label{032e}
\end{align}
\end{subequations}
\textcolor{black}{The Hermitian coefficient matrices $\mathbf{C}$, $\overline{\mathbf{C}}$, $\widetilde{\mathbf{C}}$, and $\widehat{\mathbf{C}}$, each of dimension $(M+1)\times(M+1)$, are defined as follows.}
\begingroup
\small
\setlength{\arraycolsep}{3pt}
\begin{align}
&\mathbf{C}=\notag\\
&\begin{bmatrix}
			\text{diag}\left ( \mathbf{h}_{\text{RI}} \right )  \mathbf{H}_\text{BR}\mathbf{V}\mathbf{H}_\text{BR}^H\text{diag} \left ( \mathbf{h}_{\text{RI}}^H \right ) &\text{diag}\left ( \mathbf{h}_{\text{RI}} \right ) \mathbf{H}_\text{BR}\mathbf{V}\mathbf{h}_\text{I}^H \\
			\mathbf{h}_\text{I}\mathbf{V}\mathbf{H}^H_\text{BR}\text{diag} \left ( \mathbf{h}_{\text{RI}}^H \right )&0
		\end{bmatrix}\\
		&\overline{\mathbf{C}}=\begin{bmatrix}
			\sigma_\text{R}^2\text{diag}\left ( \mathbf{h}_\text{RI}\right ) \text{diag}\left ( \mathbf{h}_\text{RI}^H\right )
			&0\\
			0& \sigma _\text{I}^2
		\end{bmatrix}\\
		&\textcolor{black}{\widetilde{\mathbf{C}}}=\notag\\
		&\begin{bmatrix}
			\text{diag}\left ( \mathbf{h}_{\text{RE}} \right )  \mathbf{H}_\text{BR}\mathbf{V}\mathbf{H}_\text{BR}^H\text{diag} \left ( \mathbf{h}_{\text{RE}}^H \right )+\textcolor{black}{\mathbf{E}_{\mathrm{RE}}} &\text{diag}\left ( \mathbf{h}_{\text{RE}} \right ) \mathbf{H}_\text{BR}\mathbf{V}\mathbf{h}_\text{E}^H \\
			\mathbf{h}_\text{E}\mathbf{V}\mathbf{H}^H_\text{BR}\text{diag} \left ( \mathbf{h}_{\text{RE}}^H \right )&0
		\end{bmatrix}\\
		&\textcolor{black}{\widehat{\mathbf{C}}}=\begin{bmatrix}
			\text{diag}\left (\mathbf{H}_\text{BR}\mathbf{v} \right )  \text{diag} \left ( \mathbf{v}^H\mathbf{H}_\text{BR}^H\right )+\sigma_\text{R}^2\mathbf{I}
			&0\\
			0&0
		\end{bmatrix}\\
		&\textcolor{black}{\mathbf{E}_{\mathrm{RE}}}= \sigma_\text{R}^2 \mathrm{diag}(\mathbf{h}_{\text{RE}}) \mathrm{diag}(\mathbf{h}_{\text{RE}}^H)\textcolor{black}{\in\mathbb{C}^{M\times M}}.
\end{align}
\endgroup
For the non-convex rank-one constraint, we adopt the SRCR algorithm~\cite{cao2017sequential}. At the $i$-th iteration, the rank-one constraint is approximated as
\begin{align}\label{SRCR_approx}
\mathbf{u}_{\max}^H( \widetilde{\mathbf{U}}^{(i)}) \widetilde{\mathbf{U}} \mathbf{u}_{\max}( \widetilde{\mathbf{U}}^{(i)}) \geq \omega^{(i)} \mathrm{Tr}( \widetilde{\mathbf{U}}),
\end{align}
where $\mathbf{u}_{\max}( \widetilde{\mathbf{U}}^{(i)} )$ represents the eigenvector corresponding to $\lambda_{\max}( \widetilde{\mathbf{U}}^{(i)})$, and the relaxation parameter $\omega^{(i)}$ is updated according to
\begin{align}
\omega^{(i+1)} = \min\left( 1, \frac{\lambda_{\max}\left( \widetilde{\mathbf{U}}^{(i+1)} \right)}{\mathrm{Tr}\left( \widetilde{\mathbf{U}}^{(i+1)} \right)} + \delta^{(i+1)} \right),
\end{align}
\textcolor{black}{where $\delta^{(i+1)} > 0$ controls the update of the rank-relaxation parameter.}

The reformulated problem is an FP problem. To proceed, we introduce auxiliary variables $\chi$ and $\varrho$ to decouple the fractional structure, which yields
\begin{subequations}\label{033}
\begin{align}
\max\limits_{\chi,\varrho,\widetilde{\mathbf{U}}} \quad &\chi \label{033a}\\
\mathrm{s.t.} \quad &\mathrm{Tr}(\mathbf{C}\widetilde{\mathbf{U}})+\mathbf{h}_\text{I}\mathbf{v}\mathbf{v}^H\mathbf{h}_\text{I}^H\geq \chi\varrho, \label{033b} \\
&\mathrm{Tr}(\overline{\mathbf{C}}\widetilde{\mathbf{U}})\leq \varrho, \label{033c} \\
&\eqref{032b},~\eqref{032c},~\eqref{032d},~\eqref{SRCR_approx}. \nonumber
\end{align}
\end{subequations}
The right-hand side $\chi\varrho$ of constraint \eqref{033b} is non-convex. We first decompose $\chi\varrho$ into the difference of two convex quadratic terms, and then apply a first-order Taylor expansion to the concave term $-\frac{1}{4}\left(\chi-\varrho\right)^2$ to construct a convex upper bound. Specifically, we have
\begin{align}\label{035}
\chi\varrho &= \frac{1}{4}\left(\chi+\varrho\right)^2-\frac{1}{4}\left(\chi-\varrho\right)^2 \nonumber \\
&\leq \frac{1}{4}\left(\chi+\varrho\right)^2 -\frac{1}{4}\left(\chi^{(i)}-\varrho^{(i)}\right)^2 \nonumber \\
&\quad -\frac{1}{2}\left(\chi^{(i)}-\varrho^{(i)}\right)\left(\chi-\chi^{(i)}-\varrho+\varrho^{(i)} \right) \nonumber \\
&\triangleq f(\chi, \varrho;\chi^{(i)}, \varrho^{(i)}).
\end{align}
The convex optimization problem can be transformed into
\begin{subequations}\label{036}
\begin{align}
\max\limits_{\chi, \varrho, \widetilde{\mathbf{U}}} \quad &\chi \label{036a}\\
\mathrm{s.t.} \quad &\mathrm{Tr}(\mathbf{C}\widetilde{\mathbf{U}})+\mathbf{h}_\text{I}\mathbf{v}\mathbf{v}^H\mathbf{h}_\text{I}^H\geq f(\chi, \varrho;\chi^{(i)}, \varrho^{(i)}), \label{036b} \\
&\eqref{033c}, \eqref{032b}, \eqref{032c}, \eqref{032d}, \eqref{SRCR_approx}. \nonumber
\end{align}
\end{subequations}
The above problem is a standard SDP problem, since all constraints are linear in the positive semidefinite matrix $\widetilde{\mathbf{U}}$ with the form of trace operations. Therefore, it can be efficiently solved by CVX. The overall procedure for optimizing the ARIS reflection coefficient matrix is summarized in Algorithm~\ref{alg:RIS_SRCR}.

\vspace{-2mm}
\subsection{Optimization of Receive FAS Positions at IR and ER}\label{ssec:FAS-IRER}
Given the transmit beamforming matrix $\mathbf{V}$, the BS FAS positions $\overline{\mathbf{p}}$, and the ARIS reflection coefficient matrix $\mathbf{U}$, we now optimize the FAS positions at the IR and ER. For the IR, the objective is to maximize the achievable rate of the downlink transmission by adjusting the receiver antenna position $\mathbf{q}_I$. The subproblem can be formulated as
\begin{align}\label{037}
\max\limits_{\mathbf{q_I}}&\frac{|\left( \mathbf{h}_\text{RI}\mathbf{U}\mathbf{H}_\text{BR}+\mathbf{h}_\text{I}\right) \mathbf{v}|^2}{\sigma^{2}_\text{R}\|\mathbf{h}_\text{RI}\mathbf{U}\|^2+\sigma^2_\text{I}}~\mathrm{s.t.}~\eqref{010c}.
\end{align}
This is also an FP problem. Similar to the approach used in the ARIS reflection coefficient optimization, we introduce auxiliary variables $\xi$ and $\eta$ to decouple the fractional structure. The problem can be equivalently reformulated as
\begin{subequations}\label{038}
\begin{align}
\max\limits_{\mathbf{q_I}}\quad &\xi \label{038a}\\
\mathrm{s.t.} \quad&\left| \left( \mathbf{h}_\text{RI}\mathbf{U}\mathbf{H}_\text{BR}+\mathbf{h}_\text{I}\right)\mathbf{v}\right|^2 \geq \xi \eta, \label{038c}\\
&{\sigma^{2}_\text{R}\|\mathbf{h}_\text{RI}\mathbf{U}\|^2+\sigma^2_\text{I}}\leq\eta, \label{038d}\\
&\eqref{010c}.
\end{align}
\end{subequations}
Let $g_I(\mathbf{q}_I) = \left| \left( \mathbf{h}_\text{RI}\mathbf{U}\mathbf{H}_\text{BR}+\mathbf{h}_\text{I}\right)\mathbf{v}\right|^2$. To clearly show the dependence on the position of the FAS at the IR, the numerator can be rewritten as
\begin{align}
\left(\mathbf{\hat{b}}_\text{RI}^H(\mathbf{q}_I)\bm{\alpha}_I + \mathbf{\hat{a}}^H(\mathbf{q}_I)\bm{\beta}_I\right) \mathbf{V} \left(\mathbf{\hat{b}}_\text{RI}^H(\mathbf{q}_I)\bm{\alpha}_I + \mathbf{\hat{a}}^H(\mathbf{q}_I)\bm{\beta}_I\right)^H,
\end{align}
in which $\bm{\alpha}_I = \bm{\Sigma}_\text{RI}\mathbf{B}_\text{RI}(\overline{\mathbf{r}})\mathbf{U}\mathbf{H}_\text{BR}$ and $\bm{\beta}_I = \bm{\Sigma}_\text{I}\mathbf{A}_\text{I}(\overline{\mathbf{p}})$ are invariant to $\mathbf{q}_I$. By defining $\bm{\mu} = \mathbf{\hat{b}}_\text{RI}^H(\mathbf{q}_I)\bm{\alpha}_I + \mathbf{\hat{a}}^H(\mathbf{q}_I)\bm{\beta}_I$, we have $g_I(\mathbf{q}_I) = \bm{\mu} \mathbf{V} \bm{\mu}^H$. Based on the FAS model, $\bm{\mu}$ can be decomposed as
\begin{align}
\bm{\mu}(\mathbf{q}_I) = \sum_{s=1}^{K_{r,\text{RI}}} e^{-j\psi_{\alpha_I,s}}\bm{\alpha}_{I,s} + \sum_{s=1}^{L_{r,\text{I}}} e^{-j\psi_{\beta_I,s}}\bm{\beta}_{I,s}.
\end{align}
 By substituting the above decomposition into $g_I(\mathbf{q}_I) = \bm{\mu} \mathbf{V} \bm{\mu}^H$ and expanding, we obtain
\begin{multline}\label{eq:gI_expand}
g_I(\mathbf{q}_I) = \sum_{s=1}^{K_{r,\text{RI}}} \sum_{l=1}^{K_{r,\text{RI}}} |\Phi_{sl}^{\alpha_I\alpha_I}| \cos(\Delta\psi_{\alpha_I,sl} + \angle\Phi_{sl}^{\alpha_I\alpha_I})\\
+ \sum_{s=1}^{L_{r,\text{I}}} \sum_{l=1}^{L_{r,\text{I}}} |\Phi_{sl}^{\beta_I\beta_I}| \cos(\Delta\psi_{\beta_I,sl} + \angle\Phi_{sl}^{\beta_I\beta_I})\\
+ 2\sum_{s=1}^{K_{r,\text{RI}}} \sum_{l=1}^{L_{r,\text{I}}} |\Phi_{sl}^{\alpha_I\beta_I}| \cos(\Delta\psi_{\alpha_I\beta_I,sl} + \angle\Phi_{sl}^{\alpha_I\beta_I}),
\end{multline}
where
\begin{align}
\Phi_{sl}^{\alpha_I\alpha_I} &= \bm{\alpha}_{I,s} \mathbf{V} \bm{\alpha}_{I,l}^H,\quad
\Phi_{sl}^{\beta_I\beta_I} = \bm{\beta}_{I,s} \mathbf{V} \bm{\beta}_{I,l}^H,\\
\Phi_{sl}^{\alpha_I\beta_I} &= \bm{\alpha}_{I,s} \mathbf{V} \bm{\beta}_{I,l}^H.
\end{align}
Since $g_I(\mathbf{q}_I)$ is non-convex, we apply SCA to construct a concave lower bound, yielding
\begin{align}
g_I(\mathbf{q}_I) &\geq g_I(\mathbf{q}_I^{(i)}) + \nabla g_I(\mathbf{q}_I^{(i)})^T (\mathbf{q}_I - \mathbf{q}_I^{(i)}) \nonumber \\
& - \frac{\kappa_I}{2}(\mathbf{q}_I - \mathbf{q}_I^{(i)})^T(\mathbf{q}_I - \mathbf{q}_I^{(i)}) \triangleq \tilde{g}_I(\mathbf{q}_I),
\end{align}
where
\begin{align}
\kappa_I &= \frac{64\pi^2}{\lambda^2} \bigg( \sum_{s=1}^{K_{r,\text{RI}}-1} \sum_{l=s+1}^{K_{r,\text{RI}}} |\Phi_{sl}^{\alpha_I\alpha_I}| + \sum_{s=1}^{L_{r,\text{I}}-1} \sum_{l=s+1}^{L_{r,\text{I}}} |\Phi_{sl}^{\beta_I\beta_I}| \nonumber \\
&+ \sum_{s=1}^{K_{r,\text{RI}}} \sum_{l=1}^{L_{r,\text{I}}} |\Phi_{sl}^{\alpha_I\beta_I}| \bigg).
\end{align}
For the noise term $h_I(\mathbf{q}_I) = \|\mathbf{h}_\text{RI}\mathbf{U}\|^2$, we define $\bm{\gamma}_I = \bm{\Sigma}_\text{RI}\mathbf{B}_\text{RI}(\overline{\mathbf{r}})\mathbf{U}$ and the coupling coefficient $\Phi_{sl}^{h_I} = \bm{\gamma}_{I,s} \bm{\gamma}_{I,l}^H$. Then $h_I(\mathbf{q}_I)$ can be expressed as
\begin{align}
h_I(\mathbf{q}_I) = \sum_{s=1}^{K_{r,\text{RI}}} \sum_{l=1}^{K_{r,\text{RI}}} |\Phi_{sl}^{h_I}| \cos(\Delta\psi_{\alpha_I,sl} + \angle\Phi_{sl}^{h_I}).
\end{align}

Since $h_I(\mathbf{q}_I)$ appears on the left-hand side of the inequality constraint, we apply SCA to have a convex upper bound, i.e.,
\begin{align}
h_I(\mathbf{q}_I) &\leq h_I(\mathbf{q}_I^{(i)}) + \nabla h_I(\mathbf{q}_I^{(i)})^T (\mathbf{q}_I - \mathbf{q}_I^{(i)}) \nonumber \\
& + \frac{\kappa_{h_I}}{2}(\mathbf{q}_I - \mathbf{q}_I^{(i)})^T(\mathbf{q}_I - \mathbf{q}_I^{(i)}) \triangleq \tilde{h}_I(\mathbf{q}_I),
\end{align}
where
\begin{align}
\kappa_{h_I} = \frac{64\pi^2}{\lambda^2} \sum_{s=1}^{K_{r,\text{RI}}-1} \sum_{l=s+1}^{K_{r,\text{RI}}} |\Phi_{sl}^{h_I}|.
\end{align}
Here, $\kappa_I$ and $\kappa_{h_I}$ are closed-form upper bounds on the spectral norm of the Hessian matrices $\nabla^2 g_I(\mathbf{q}_I)$ and $\nabla^2 h_I(\mathbf{q}_I)$, respectively, derived following a similar approach to Appendix~\ref{appendix:kappa}. The gradients $\nabla g_I(\mathbf{q}_I)$ and $\nabla h_I(\mathbf{q}_I)$ are obtained analogously to the BS case in Appendix~\ref{appendix:gradient_f}.

Similar to the ARIS reflection coefficient optimization, by applying the convex upper bound $\xi\eta \leq f(\xi, \eta; \xi^{(i)}, \eta^{(i)})$ in \eqref{035}, the subproblem at the $i$-th iteration is recast as
\begin{subequations}\label{039}
\begin{align}
\max\limits_{\mathbf{q}_I, \xi, \eta} \quad & \xi \label{039a}\\
\mathrm{s.t.} \quad & \tilde{g}_I(\mathbf{q}_I) \geq f(\xi, \eta; \xi^{(i)}, \eta^{(i)}), \label{039b}\\
& \tilde{h}_I(\mathbf{q}_I) \leq \frac{\eta - \sigma^2_\text{I}}{\sigma^{2}_\text{R}}, \label{039c}\\
&\eqref{010c}.
\end{align}
\end{subequations}
\textcolor{black}{For the ER, we optimize $\mathbf{q}_E$ to maximize harvested power.} Let $g_E(\mathbf{q}_E) = \mathbf{h}_{\text{t}}\mathbf{V}\mathbf{h}_{\text{t}}^H + \sigma^2_\text{R}\|\mathbf{h}_\text{RE}\mathbf{U}\|^2$. The problem becomes
\begin{align}\label{040}
\max\limits_{\mathbf{q_E}} & g_E(\mathbf{q}_E)~\mathrm{s.t.}~\eqref{010c}.
\end{align}
The gradient and the closed-form upper bound on the spectral norm of the Hessian of $g_E(\mathbf{q}_E)$ can be derived analogously to the IR case. Leveraging SCA, the resulting convex subproblem at the $i$-th iteration is given by
\begin{align}\label{041}
\max\limits_{\mathbf{q}_E} & -\frac{\kappa_E}{2} \mathbf{q}_E^T \mathbf{q}_E + (\nabla g_E(\mathbf{q}_E^{(i)}) + \kappa_E \mathbf{q}_E^{(i)})^T \mathbf{q}_E~\mathrm{s.t.}~\eqref{010c}.
\end{align}
The IR subproblem \eqref{039} and the ER subproblem \eqref{041} are a QCQP and a standard quadratic program (QP), respectively, both of which can be efficiently solved by CVX. \textcolor{black}{The closed-form Hessian spectral norm bounds hold throughout the antenna movement regions and yield conservative quadratic surrogates with matching values and gradients at each expansion point. The ARIS output power majorization for BS position updates, spacing linearization, and auxiliary product approximation satisfy the corresponding bounding and tangency conditions. These closed-form bounds avoid numerical Hessian norm estimation and iterative tuning of curvature parameters.} The overall AO-based algorithm for solving \eqref{010} is given in Algorithm~\ref{alg:AO}.

\begin{algorithm}[t]
\caption{The Proposed SRCR Algorithm based on SCA for Solving \eqref{032}}\label{alg:RIS_SRCR}
{\small
\begin{algorithmic}[1]
		\STATE \textbf{Initialize:} $\widetilde{\mathbf{U}}^{(0)}$, $\chi^{(0)}$, $\varrho^{(0)}$, $\omega^{(0)}$, $\delta^{(0)}$, $p := 0$.
		\WHILE{Increase of the achievable rate $R$ is above $\epsilon_2$}
		\IF{Problem \eqref{036} has a solution}
		\STATE Update $\widetilde{\mathbf{U}}^{(p+1)}$ by solving Problem \eqref{036} and let $\delta^{(p+1)} = \delta^{(0)}$;
		\ELSE
		\STATE Update $\widetilde{\mathbf{U}}^{(p+1)} = \widetilde{\mathbf{U}}^{(p)}$;
		\STATE Update $\delta^{(p+1)} = \delta^{(p)}/2$;
		\ENDIF
		\STATE Update $\omega^{(p+1)} = \min\left( 1, \frac{\lambda_{\max}\left( \widetilde{\mathbf{U}}^{(p+1)} \right)}{\mathrm{Tr}\left( \widetilde{\mathbf{U}}^{(p+1)} \right)} + \delta^{(p+1)} \right)$;
		\STATE $p := p + 1$;
		\ENDWHILE
		\STATE Obtain $\mathbf{U}$ by decomposing $\widetilde{\mathbf{U}}$.
\end{algorithmic}}
\end{algorithm}

\begin{algorithm}[t]
\caption{The Proposed AO Algorithm for Solving \eqref{010}}\label{alg:AO}
{\small
\begin{algorithmic}[1]
		\STATE \textcolor{black}{\textbf{Initialize:} Set $\overline{\mathbf{p}}$ using a feasible centered grid.}
		\STATE \textcolor{black}{Set $\mathbf{q}_I$ and $\mathbf{q}_E$ to their region centers.}
		\STATE \textcolor{black}{Set $\mathbf{U}=\mathbf{0}$, solve the beamforming SDR, and recover $\mathbf{V}$.}
		\STATE \textcolor{black}{Verify constraints \eqref{010e}--\eqref{010h} before starting the outer loop.}
		\STATE \textcolor{black}{\textbf{Safeguard:} Reject infeasible or rate-decreasing updates.}
		\WHILE{\textcolor{black}{the relative change in $R$ exceeds $\epsilon$}}
		\STATE \textcolor{black}{Update $\mathbf{V}$ by SDR and rank-one recovery.}
		\STATE \textcolor{black}{Verify constraints \eqref{010e}--\eqref{010h}.}
		\WHILE{Increase of $R$ is above $\epsilon_1$}
		\FOR{$n = 1 \to N$}
		\STATE Update $\mathbf{p}_n$ by solving Problem \eqref{028};
		\ENDFOR
		\ENDWHILE
		\STATE Update $\mathbf{U}$ by solving Problem \eqref{036};
		\WHILE{Increase of $R$ is above $\epsilon_3$}
		\STATE Update $\mathbf{q}_I$ by solving Problem \eqref{039};
		\ENDWHILE
		\WHILE{Increase of $Q$ is above $\epsilon_4$}
		\STATE Update $\mathbf{q}_E$ by solving Problem \eqref{041};
		\ENDWHILE
		\ENDWHILE
		\STATE \textcolor{black}{Refit $\mathbf{V}$ using SDR and rank-one recovery.}
		\STATE \textcolor{black}{Verify the original constraints.}
		\STATE \textcolor{black}{\textbf{Output:} A feasible solution obtained by the proposed algorithm.}
\end{algorithmic}}
\end{algorithm}

{\color{black}
\noindent\textit{Convergence Analysis:}
Starting from a feasible initialization, Algorithm~2 generates candidate block updates using SDR, SRCR, FP, and SCA. After any required recovery, candidates are checked against the original constraints and achievable rate. Under exact checks, only feasible, rate-nondecreasing updates are accepted. Otherwise, the previous block is retained. Let $R^{(k)}$ denote the original achievable rate after outer iteration $k$. Within that iteration, $R_{\mathbf{x}}^{(k)}$ denotes the rate retained after updating block $\mathbf{x}$. Then,
\[
\begin{aligned}
R^{(k-1)}
&\leq R_{\mathbf{V}}^{(k)}
\leq R_{\overline{\mathbf{p}}}^{(k)}
\leq R_{\mathbf{U}}^{(k)}\\
&\leq R_{\mathbf{q}_I}^{(k)}
=R^{(k)}.
\end{aligned}
\]
The final equality holds because updating the ER position leaves the IR rate unchanged when the other variables are fixed. Finite power budgets, compact antenna regions, continuous channels, and positive receiver noise bound the rate from above. Thus, the objective values converge, without establishing convergence of all variables, KKT stationarity, or local/global optimality.
}

{\color{black}
\noindent\textit{Complexity Analysis:}
The complexity of solving an SDP with matrix order $n$ and $m$ scalar affine constraints can be estimated as $\mathcal{O}\big(\sqrt{n}(mn^3+m^2n^2+m^3)\ell_{\mathrm s}\big)$~\cite{henrion2013optimization}, where $\ell_{\mathrm s}=\ln(1/\epsilon_{\mathrm s})$ and $\epsilon_{\mathrm s}$ denotes the solver accuracy. The beamforming SDR in \eqref{013} has $n=N$ and $m=3$. One BS position update has two real variables and $\mathcal{O}(N)$ spacing constraints, giving a solver cost of $\mathcal{O}(N^{1.5}\ell_{\mathrm s})$. One ARIS update has a PSD matrix of order $M+1$, a fixed number of affine constraints, and auxiliary constraints of fixed dimension, giving $\mathcal{O}((M+1)^{3.5}\ell_{\mathrm s})$. The IR and ER position subproblems have fixed dimensions and constraint counts, giving $\mathcal{O}(\ell_{\mathrm s})$ each. Channel reconstruction, coefficient evaluation, feasibility checks, and spectral calculations contribute an additional arithmetic cost conservatively bounded by $\mathcal{O}(C_{\mathrm{mat}})$ per individual update, where $C_{\mathrm{mat}}=N^3+M^3+L^3$ and $L$ is the maximum path count among the modeled links. Accounting for these repeated computations gives
\[
\begin{aligned}
\mathcal{O}\Bigg(I_{\mathrm{AO}}\Big\{&\Big[3N^{3.5}+9N^{2.5}+27N^{0.5}\\
&+NI_{\mathrm B}N^{1.5}+I_{\mathrm S}(M+1)^{3.5}+I_{\mathrm I}+I_{\mathrm E}\Big]\ell_{\mathrm s}\\
&+\Big[1+NI_{\mathrm B}+I_{\mathrm S}+I_{\mathrm I}+I_{\mathrm E}\Big]C_{\mathrm{mat}}\Big\}\Bigg).
\end{aligned}
\]
Here, $I_{\mathrm{AO}}$ is the outer iteration count. The bounds $I_{\mathrm B}$, $I_{\mathrm I}$, and $I_{\mathrm E}$ denote the numbers of BS SCA sweeps, IR updates, and ER updates per outer iteration, respectively. Each BS sweep updates all $N$ antennas. The bound $I_{\mathrm S}$ counts the joint FP and SRCR iterations. With fixed initialization and recovery budgets, these additional steps do not change the stated order. This expression is a conservative upper estimate, rather than a tight operation count.
\par}

\vspace{-2mm}
\section{Numerical Results}
\textcolor{black}{This section evaluates the IR rate gains of joint FAS and ARIS optimization subject to the harvested power requirement. Algorithmic comparisons examine repeated AO and alternative ARIS optimization methods. Beamformer rank-one recovery, computational cost, and solution sensitivity are assessed separately. At the system level, we then examine the tradeoff between rate and harvested power and how power budgets, array sizes, movable regions, and propagation conditions affect these gains.}
\textcolor{black}{The default simulation parameters are summarized in Table~\ref{tab:simulation_parameters} and apply unless otherwise stated.}
\begin{table}[!t]
\centering
\color{black}
\caption{Default simulation parameters.}
\label{tab:simulation_parameters}
\footnotesize
\renewcommand{\arraystretch}{1.12}
\setlength{\tabcolsep}{3pt}
\begin{tabular}{@{}>{\raggedright\arraybackslash}p{0.42\columnwidth}>{\raggedright\arraybackslash}p{0.54\columnwidth}@{}}
\hline
\textbf{Parameter} & \textbf{Default value} \\
\hline
Carrier frequency and wavelength & $1.2$~GHz, $\lambda=0.25$~m \\
Fluid antennas and ARIS elements & $N=4$ (BS), $M=4$ (ARIS), one fluid antenna at each receiver \\
Transmit and receive path counts & $L_{t,i}=L_{r,i}=K_{t,i}=K_{r,i}=L=3$ \\
BS, ARIS, and IR coordinates & $(0,0,0)$, $(30,0,5)$, $(70,10,0)$~m \\
Default initial local IR and ER antenna positions & $\mathbf{q}_i^{(0)}=[0,0]^{\mathrm T}$~m, $i\in\{\mathrm I,\mathrm E\}$ \\
BS region side length and minimum antenna spacing & $A=4\lambda$, $D=\lambda/2$ \\
AoD and AoA range & $[0,\pi]$~rad \\
Channel gain and distance & $K_0=-30$~dB, $d_0=1$~m \\
Path loss exponents & $\alpha_{\mathrm{BR}}=2.2$, $\alpha_{\mathrm{RI}}=\alpha_{\mathrm I}=3$ \\
Rician factor and ER power ratio & $K_{\mathrm{Ric}}=0.5$, $\iota=1$ (linear) \\
BS transmit and ARIS output power budgets & $P_0=20$~dBm, $P_1=10$~dBm \\
Noise powers per ARIS element and at the IR & $\sigma_{\mathrm R}^{2}=\sigma_{\mathrm I}^{2}=-70$~dBm \\
EH threshold and conversion efficiency & $\bar Q=0$~dBm (normalized ER links), $\tau=0.5$ \\
Outer and inner stopping tolerances & $\epsilon=10^{-3}$, $\epsilon_1=\epsilon_3=\epsilon_4=10^{-4}$, $\epsilon_2=10^{-6}$ \\
Channel realizations and initialization & 100 independent realizations, one deterministic initialization per realization \\
Circuit and DC bias powers per element & $P_{\mathrm C}=-10$~dBm, $P_{\mathrm{DC}}=-5$~dBm \\
Nominal amplifier efficiency & $\eta_{\mathrm{amp}}=1$ \\
\hline
\end{tabular}
\end{table}
\textcolor{black}{We set $\tau=0.5$ for the linear energy-harvesting model.} \textcolor{black}{The BS defines the coordinate reference for the non-collinear BS--ARIS--IR geometry. The IR and ER are separate receivers, and the BS--IR link is used for information transmission.} \textcolor{black}{The movable region for the BS is $[-\frac{A}{2}, \frac{A}{2}] \times [-\frac{A}{2}, \frac{A}{2}]$, and that for the IR and ER is $[-\frac{A}{4}, \frac{A}{4}] \times [-\frac{A}{4}, \frac{A}{4}]$.}
\textcolor{black}{The ARIS uses an $M_x\times M_y$ rectangular grid, where $M_xM_y=M$ and the two dimensions are chosen as close as possible. When varying $M$, the nominal region $A\times A$ remains fixed, whereas the element spacings $d_x=A/M_x$, $d_y=A/M_y$, and the element-center spans vary.}
\textcolor{black}{Using the Fraunhofer criterion $d_{\mathrm F}=2D_{\mathrm{ap}}^2/\lambda$ and conservatively taking the diagonal of the $4\lambda\times4\lambda$ BS movable region as the aperture dimension $D_{\mathrm{ap}}$, we obtain $d_{\mathrm F}\approx16$ m. Both the BS--ARIS and BS--IR links lie beyond this boundary, supporting the adopted far-field model.} \textcolor{black}{The AoD and AoA are assumed to be i.i.d.~over the range in Table~\ref{tab:simulation_parameters}.}
\textcolor{black}{We consider both line-of-sight (LoS) and non-line-of-sight (NLoS) propagation for the BS-ARIS and ARIS-IR links, with the path response matrices modeled as follows:} $\bm{\Sigma}_k[1, 1] \sim \mathcal{CN}\left(0, K_0 \left(\frac{d_k}{d_0}\right)^{-\alpha_k} \textcolor{black}{K_{\mathrm{Ric}}/(K_{\mathrm{Ric}} + 1)}\right)$ for $k \in \textcolor{black}{\{\text{BR}, \text{RI}\}}$ and $\bm{\Sigma}_k[l, l] \sim \mathcal{CN}\left(0, K_0 \left(\frac{d_k}{d_0}\right)^{-\alpha_k} /((\textcolor{black}{K_{\mathrm{Ric}}} + 1)(L-1))\right)$ for $l = 2, 3, \dots, L$, \textcolor{black}{where $K_{\mathrm{Ric}}=0.5$ denotes the nominal ratio of average LoS power to total NLoS power for these two links.}
\textcolor{black}{For the BS-IR link, we consider only NLoS propagation, with independent path coefficients distributed as~\cite{yao2025fas} $\bm{\Sigma}_{\mathrm I}[l,l] \sim \mathcal{CN}\left(0,K_0\left(\frac{d_{\mathrm I}}{d_0}\right)^{-\alpha_{\mathrm I}}/L\right)$, $l=1,\ldots,L$.}
\textcolor{black}{The distance-dependent path loss is characterized by $K_0 \left(\frac{d_k}{d_0}\right)^{-\alpha_k}$, where $K_0$ is the channel gain at distance $d_0$ and $\alpha_k$ is the path loss exponent.}
For the ARIS-ER and BS-ER links, the path response matrices are modeled as~\cite{zhou2025fluid} $\bm{\Sigma}_k[1, 1] \sim \mathcal{CN}(0, \iota/(\iota+1))$ and $\bm{\Sigma}_k[l, l] \sim \mathcal{CN}(0, 1/((\iota+1)(L-1)))$ for $k \in \{\text{RE}, \text{E}\}$ and $l = 2, 3, \dots, L$, \textcolor{black}{where $\iota=1$ denotes the nominal ratio of average LoS power to total NLoS power in the normalized ER channel model.} \textcolor{black}{For the normalized ER links, the large-scale average gains are specified directly rather than derived from a global ER location; $\mathbf{q}_\text{E}$ denotes the local antenna position within $\mathcal{Z}_\text{E}$ and determines the position-dependent variations of the equivalent ER channels.}
\textcolor{black}{For the adopted normalized BS--ER and ARIS--ER channel models, the numerical evaluation uses a minimum harvested power requirement of $\bar Q=0$ dBm.}
\textcolor{black}{In the simulations of the proposed method, the rate, harvested power, and ARIS output power are evaluated using compact channel expressions, whereas antenna position updates use analytical derivatives of the corresponding scalar functions, implemented through equivalent complex-exponential expressions.}

{\color{black}
For Passive, the reflection amplitudes are fixed at unity and the phases are optimized. The default circuit and active element DC bias powers in Table~\ref{tab:simulation_parameters} follow~\cite{long2021active,yao2025fas}. The circuit power $P_{\mathrm C}$ is shared by active and passive elements. To match the surface power budget under the adopted accounting, we determine the passive element count as follows (powers in linear units)
\begin{align}
M_{\mathrm p} = \left\lfloor\frac{P_1/\eta_{\mathrm{amp}} + M(P_{\mathrm C} + P_{\mathrm{DC}})}{P_{\mathrm C}}\right\rfloor.
\label{eq:passive_element_budget}
\end{align}
Here, $0<\eta_{\mathrm{amp}}\leq1$ denotes the amplifier efficiency, with the value in Table~\ref{tab:simulation_parameters} used for nominal power accounting.
\par}

\subsection{\textcolor{black}{Algorithmic Performance and Solution Sensitivity}}
\label{subsec:algorithmic_performance}
\begin{figure}[!t]
\centering
\includegraphics[width=0.80\columnwidth]{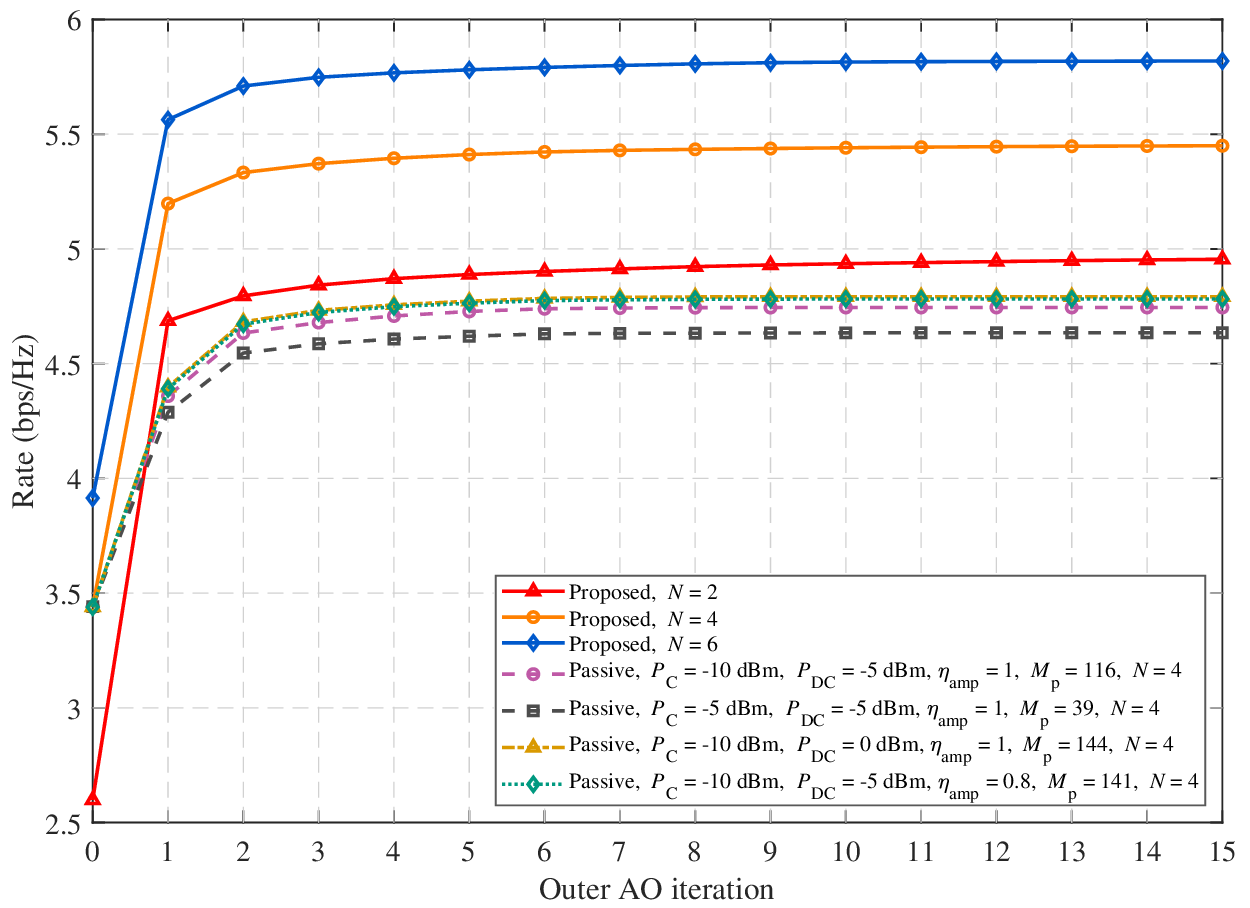}
\caption{\textcolor{black}{Outer AO rate trajectories of Proposed and Passive under different power accounting settings.}}\label{fig:convergence}
\vspace{-4mm}
\end{figure}

\textcolor{black}{Fig.~\ref{fig:convergence} shows the outer AO rate of Proposed and Passive at $P_0=20$~dBm, $P_1=10$~dBm, and $M=4$. Proposed is evaluated for $N=2,4,6$, whereas all four Passive configurations use $N=4$. Each curve is averaged over valid independent channel realizations, and Proposed uses one deterministic initialization per realization. Most of the rate improvement occurs during the first few outer iterations, followed by progressively smaller changes. At the last plotted iteration, Proposed achieves average rates of approximately 4.955, 5.450, and 5.819~bps/Hz for $N=2,4,6$, respectively. Increasing $N$ from 2 to 6 therefore provides a rate improvement of approximately $17.4\%$.}

\textcolor{black}{The four Passive configurations in Fig.~\ref{fig:convergence} are determined by \eqref{eq:passive_element_budget}, while Proposed retains the same RF optimization settings at $N=4$. The default accounting configuration has $M_{\mathrm p}=116$ and an average rate of approximately 4.745~bps/Hz at the last plotted iteration. Increasing the shared circuit power $P_{\mathrm C}$ to $-5$~dBm reduces $M_{\mathrm p}$ to 39 and the rate to 4.635~bps/Hz. Separately increasing $P_{\mathrm{DC}}$ to 0~dBm or reducing $\eta_{\mathrm{amp}}$ to 0.8 gives $M_{\mathrm p}=144$ and 141, with rates of approximately 4.792 and 4.782~bps/Hz, respectively. All other accounting parameters retain their reference values in each case. The relative rate advantage of Proposed at $N=4$ ranges from approximately $13.7\%$ to $17.6\%$ across these four configurations.}

\textcolor{black}{The higher rates at larger $N$ are consistent with additional spatial degrees of freedom for joint positioning and beamforming. Under the adopted accounting at fixed $P_1$, higher $P_{\mathrm C}$ reduces Passive's matched element count, whereas higher $P_{\mathrm{DC}}$ or lower $\eta_{\mathrm{amp}}$ increases it. These changes affect only the matched Passive configuration and its coherent combining gain, leaving Proposed's RF optimization settings unchanged. Proposed achieves higher average rates than Passive in all four tested configurations at this operating point, with gains depending on the accounting parameters.}

{\color{black}
\noindent\textit{Rank-one recovery within AO:} In Algorithm~2, rank-one recovery supplies the beamforming vector used by the subsequent AO updates. We examined this step using 100 independent channel realizations at $P_0=20$~dBm and $N=4$. All 1,600 valid beamforming SDR solutions were numerically rank one, with a mean $\rho_V$ of 1.0000. In the tested cases, recovery using the principal eigenvector yielded feasible beamforming vectors within numerical tolerance, without Gaussian randomization. With $\Delta R=\max\{0,R_{\mathrm{SDR}}-R_{\mathrm{rec}}\}$, the mean and maximum recovery losses were approximately $6.8\times10^{-10}$ and $6.6\times10^{-9}$~bps/Hz, respectively. Thus, the tested beamforming recovery step maintained feasibility with negligible rate loss.

}

{\color{black}
\noindent\textit{Computational cost of AO:} For the same 100 channel realizations with $N=4$, $M=4$, $L=3$, $P_0=20$~dBm, and $P_1=10$~dBm, the runtime evaluation used a fixed budget of 15 outer AO iterations. The average serial runtime was 213.48s per realization. Across these runs, 109,564 convex subproblems were attempted, of which 99,766 yielded usable solutions. The implementation used MATLAB R2024b, CVX~2.2, and SDPT3 on an AMD Ryzen~7 9800X3D processor. The timing includes initialization, all nested updates, recovery, and final feasibility checks, but excludes channel generation and file saving. This measurement corresponds to the specified iteration budget, rather than the time required to satisfy an outer stopping tolerance.
\par}

\begin{figure}[!t]
\centering
\includegraphics[width=0.80\columnwidth]{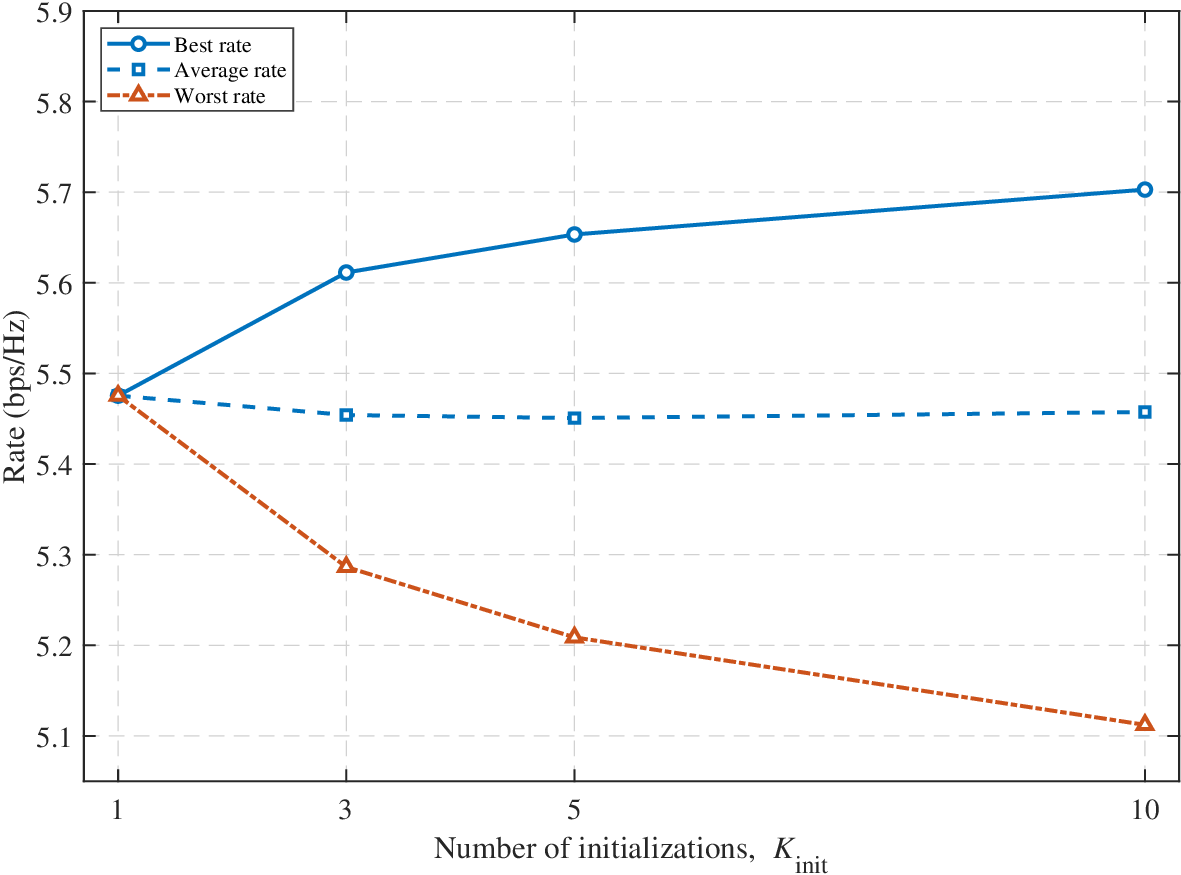}
\caption{\textcolor{black}{Achievable rate versus the number of initializations.}}
\label{fig:initialization_sensitivity}
\vspace{-3mm}
\end{figure}

\textcolor{black}{Fig.~\ref{fig:initialization_sensitivity} examines initialization sensitivity at $P_0=20$~dBm and $N=4$. Each channel realization uses one default initialization from Algorithm~2 and nine independently generated random feasible initializations. Initializations vary the BS antenna positions, ARIS coefficients, and IR and ER antenna positions, with path gains and angles fixed within each channel realization. For $K_{\mathrm{init}}=1,3,5,$ and $10$, the average, best, and worst final feasible rates are computed over the first $K_{\mathrm{init}}$ starts within each channel. These statistics are then averaged over 100 independent channel realizations. The average rate remains between 5.4507 and 5.4755~bps/Hz, supporting the default initialization as a useful single-start baseline under the tested settings. At $K_{\mathrm{init}}=10$, the mean within-channel sample standard deviation is 0.1865~bps/Hz, indicating that individual outcomes still vary across initializations. The best rate increases and the worst rate decreases as additional starts reveal a wider range of feasible solutions. Selecting the best of ten starts increases the average rate from 5.4755 to 5.7029~bps/Hz, without changing the power budgets or antenna resources. This best-of-ten value is an empirical feasible reference, not a certified global optimum or upper bound. At $K_{\mathrm{init}}=10$, converged runs require an average of 6.45 complete outer AO iterations per start. Thus, multi-start AO helps identify more favorable combinations of antenna positions, beamforming, and ARIS coefficients, further improving the achievable rate of the joint design.}

\begin{figure}[!t]
\centering
\includegraphics[width=0.80\columnwidth]{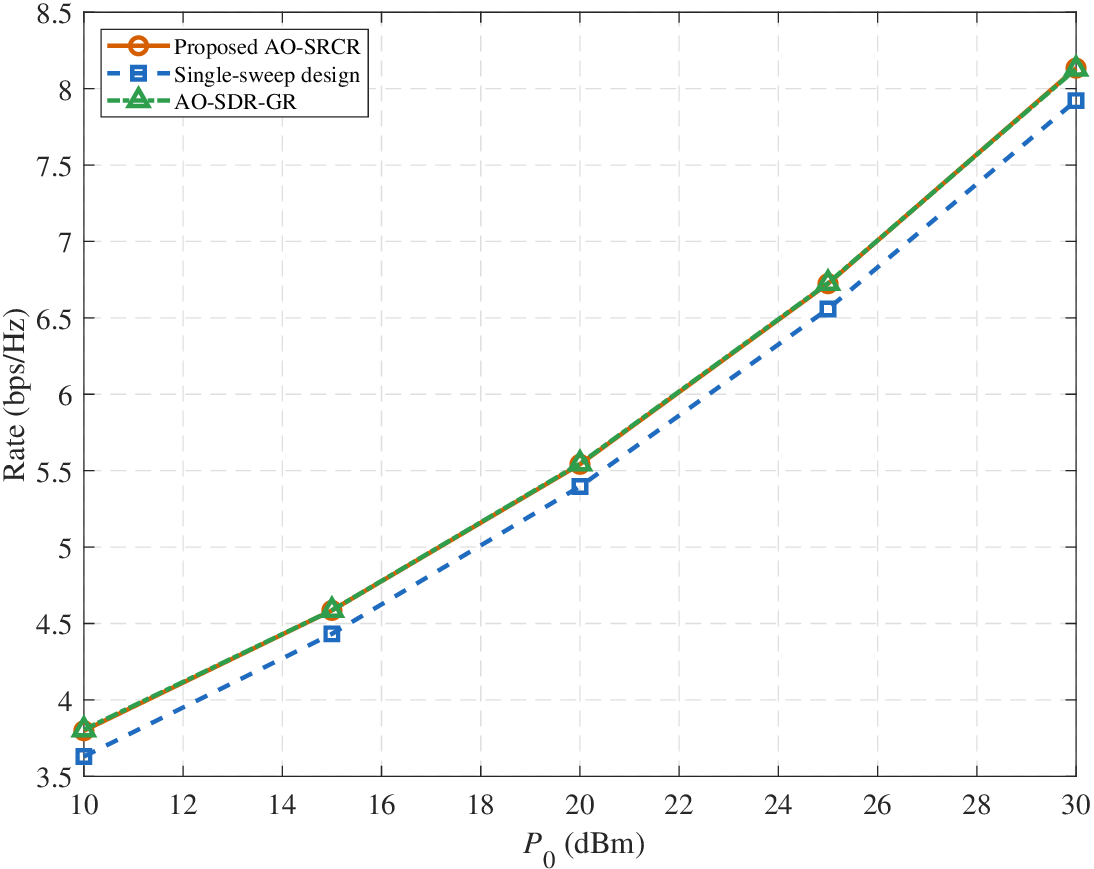}
\caption{\textcolor{black}{Achievable rate versus the BS transmit power budget $P_0$ for different algorithmic designs.}}\label{fig:algorithmic_comparison}
\vspace{-4mm}
\end{figure}

\textcolor{black}{Fig.~\ref{fig:algorithmic_comparison} compares the proposed AO--SRCR method with the single-sweep sequential design and AO--SDR--GR. At each power setting, averages use only channel realizations yielding valid final solutions for all three methods. The single-sweep design follows the same initialization and order of block updates as AO--SRCR but performs one complete block-update sweep without repeating the outer AO cycle. All three methods apply a common final beamformer refit after fixing the antenna positions and ARIS coefficients. AO--SDR--GR retains the repeated AO updates and replaces SRCR in the ARIS block with SDR followed by 500 Gaussian randomization trials. AO--SRCR achieves gains in average rate of $2.52\%$ to $4.64\%$ over the single-sweep design. AO--SRCR and AO--SDR--GR achieve comparable average rates, with neither method consistently outperforming the other across the tested transmit power settings. The SDR objective for a fixed ARIS subproblem is not treated as a global upper bound on the original joint problem.}

\begin{figure}[!t]
\centering
\includegraphics[width=0.80\columnwidth]{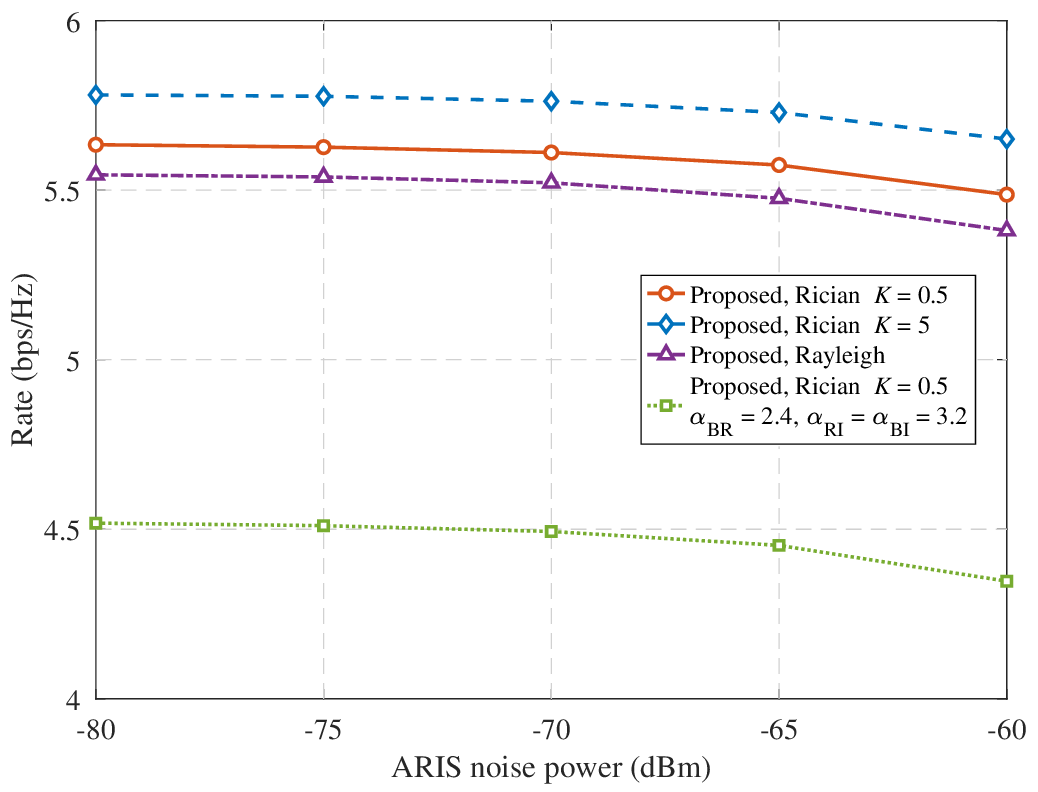}
\caption{\textcolor{black}{Average achievable rate versus ARIS noise power under different fading and path loss conditions.}}\label{fig:robustness_noise}
\end{figure}

\textcolor{black}{We examine the sensitivity of Proposed to ARIS noise power under representative Rician, Rayleigh, and path loss settings in Fig.~\ref{fig:robustness_noise}. As the ARIS noise power increases from $-80$ to $-60$ dBm, the average achievable rate decreases by approximately $2.3\%$--$3.8\%$ across the four configurations. These results indicate limited rate sensitivity to ARIS noise over the tested range. The Rician configuration with $K_{\mathrm{Ric}}=5$ achieves higher average rates than the $K_{\mathrm{Ric}}=0.5$ and Rayleigh configurations throughout the tested noise range. Increasing the path loss exponents produces a more pronounced rate reduction. At $-70$ dBm, this change reduces the average rate from $5.611$ to $4.493$ bps/Hz for $K_{\mathrm{Ric}}=0.5$. Within the evaluated scenarios, the tested path loss change has a larger effect on the average rate than the tested fading changes.}

\subsection{\textcolor{black}{System Performance Evaluation}}
\label{subsec:system_performance}
\textcolor{black}{The system-level comparisons use the configurations summarized in Table~\ref{tab:baseline_configurations}. All schemes use the same BS transmit power budget $P_0$ and minimum harvested power requirement $\bar Q$ at each operating point. All active-RIS schemes share the output power budget $P_1$ and element count $M$.}

\begin{table*}[t]
\centering
\color{black}
\caption{Configurations of the considered schemes.}
\label{tab:baseline_configurations}
\renewcommand{\arraystretch}{1.16}
\setlength{\tabcolsep}{4pt}
\small
\begin{tabular*}{\textwidth}{@{\extracolsep{\fill}}l*{7}{c}@{}}
\hline
\textbf{Scheme} & \shortstack{\textbf{BS}\\\textbf{positions}} & \shortstack{\textbf{IR}\\\textbf{position}} & \shortstack{\textbf{ER}\\\textbf{position}} & \shortstack{\textbf{BS}\\\textbf{beamforming}} & \shortstack{\textbf{RIS}\\\textbf{phases}} & \shortstack{\textbf{RIS}\\\textbf{amplitudes}} & \shortstack{\textbf{RIS}\\\textbf{elements}} \\
\hline
Proposed & Opt. & Opt. & Opt. & Opt. & Opt. & Opt. & $M$ \\
Passive & Opt. & Opt. & Opt. & Opt. & Opt. & Not opt. & $M_{\mathrm p}$ \\
FAS-only SWIPT (w/o ARIS) & Opt. & Opt. & Opt. & Opt. & -- & -- & 0 \\
Active RIS-only SWIPT (FPA) & Fixed & Fixed & Fixed & Opt. & Opt. & Opt. & $M$ \\
EFA & Fixed & Fixed & Opt. & Opt. & Opt. & Opt. & $M$ \\
IFA & Fixed & Opt. & Fixed & Opt. & Opt. & Opt. & $M$ \\
TFA & Opt. & Fixed & Fixed & Opt. & Opt. & Opt. & $M$ \\
RFA & Fixed & Opt. & Opt. & Opt. & Opt. & Opt. & $M$ \\
Random RIS & Opt. & Opt. & Opt. & Opt. & Not opt. & Not opt. & $M$ \\
\hline
\end{tabular*}
\par\smallskip
\parbox{\textwidth}{\footnotesize FPA denotes fixed-position antennas. TFA, IFA, and EFA optimize antenna positions only at the BS, IR, and ER, respectively. RFA optimizes both IR and ER antenna positions while keeping the BS antenna positions fixed. ``Opt.'' denotes optimization, ``Fixed'' denotes a quantity held constant during optimization, and ``--'' denotes the absence of the corresponding RIS component.}
\end{table*}

\textcolor{black}{For Random RIS, the ARIS phases are independently drawn from $\mathcal U[0,2\pi)$, and the amplitudes are fixed at 20 on a linear scale. An independent random phase vector is used for each channel realization. The resulting reflection coefficients remain fixed throughout optimization and are not rescaled with $P_1$. When $M$ changes, a new $M$-dimensional phase vector is generated for the current element count. Each channel realization contributes one random configuration to the reported average at each setting.}

\begin{figure}
\centering
\includegraphics[width=0.80\columnwidth]{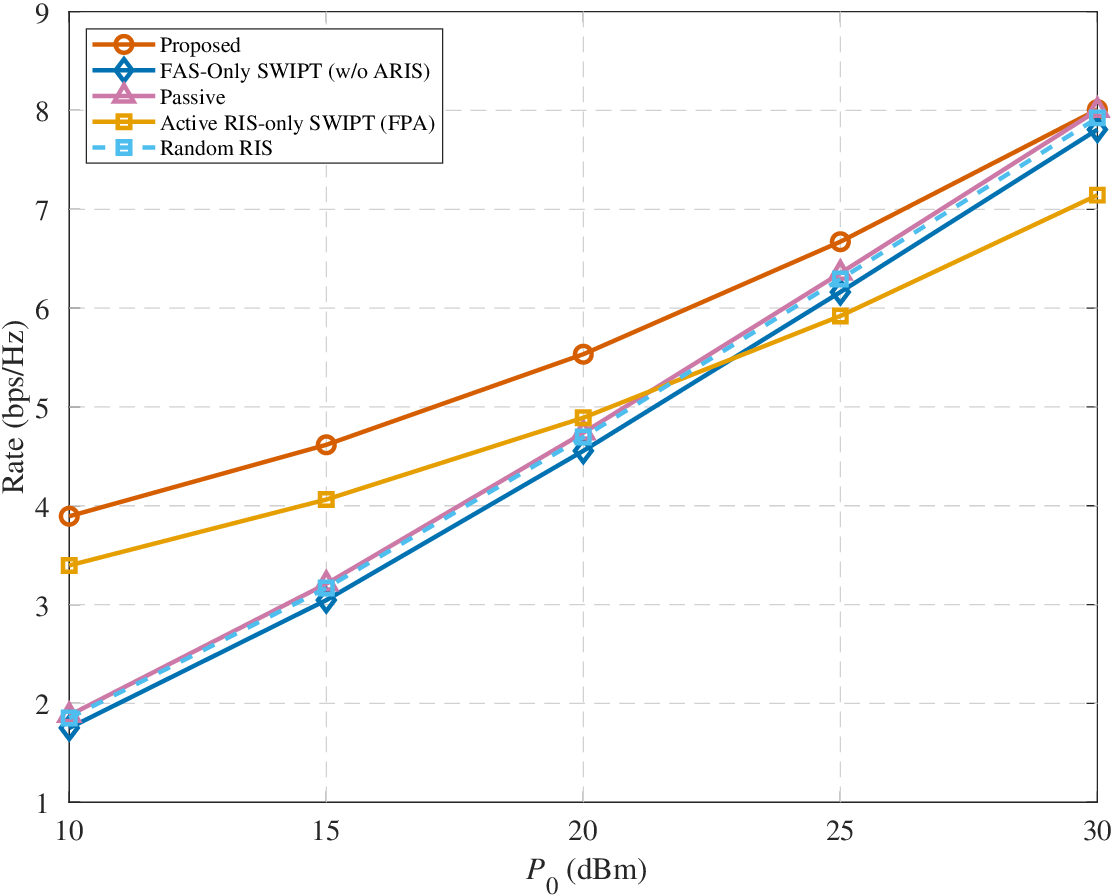}
\caption{\textcolor{black}{Achievable rate versus the BS transmit power budget $P_0$.}}\label{fig:passive_compare}
\vspace{-4mm}
\end{figure}

\textcolor{black}{Fig.~\ref{fig:passive_compare} shows that all schemes benefit from increasing the BS transmit power budget. As $P_0$ increases from $10$ to $30$ dBm, Proposed's relative rate gain over FPA decreases from $14.7\%$ to $12.1\%$. With the same active surface, antenna position optimization adjusts multipath phases and reshapes the effective information and energy channels. This provides additional spatial degrees of freedom for serving the IR while satisfying the ER's harvested power requirement. The observed gain is relatively stable over the considered BS transmit power range.}

\textcolor{black}{Proposed's relative rate gain over Passive falls from $107.2\%$ to approximately $0.1\%$ over the same range under the adopted surface power accounting. At low BS powers, active amplification strengthens weak reflected signals, while phase optimization supports constructive combining at the IR. For fixed $P_1$, weaker incident signals permit larger amplification coefficients under the aggregate output power constraint. However, amplified noise also consumes this budget and limits the received SINR. At higher BS powers, stronger direct and passively reflected signals reduce the relative benefit of amplification under fixed $P_1$. These trends depend on the linear-amplification model, and practical per-element gain or output power limits may alter the comparison.}

\begin{figure}[!t]
\centering
\includegraphics[width=0.80\columnwidth]{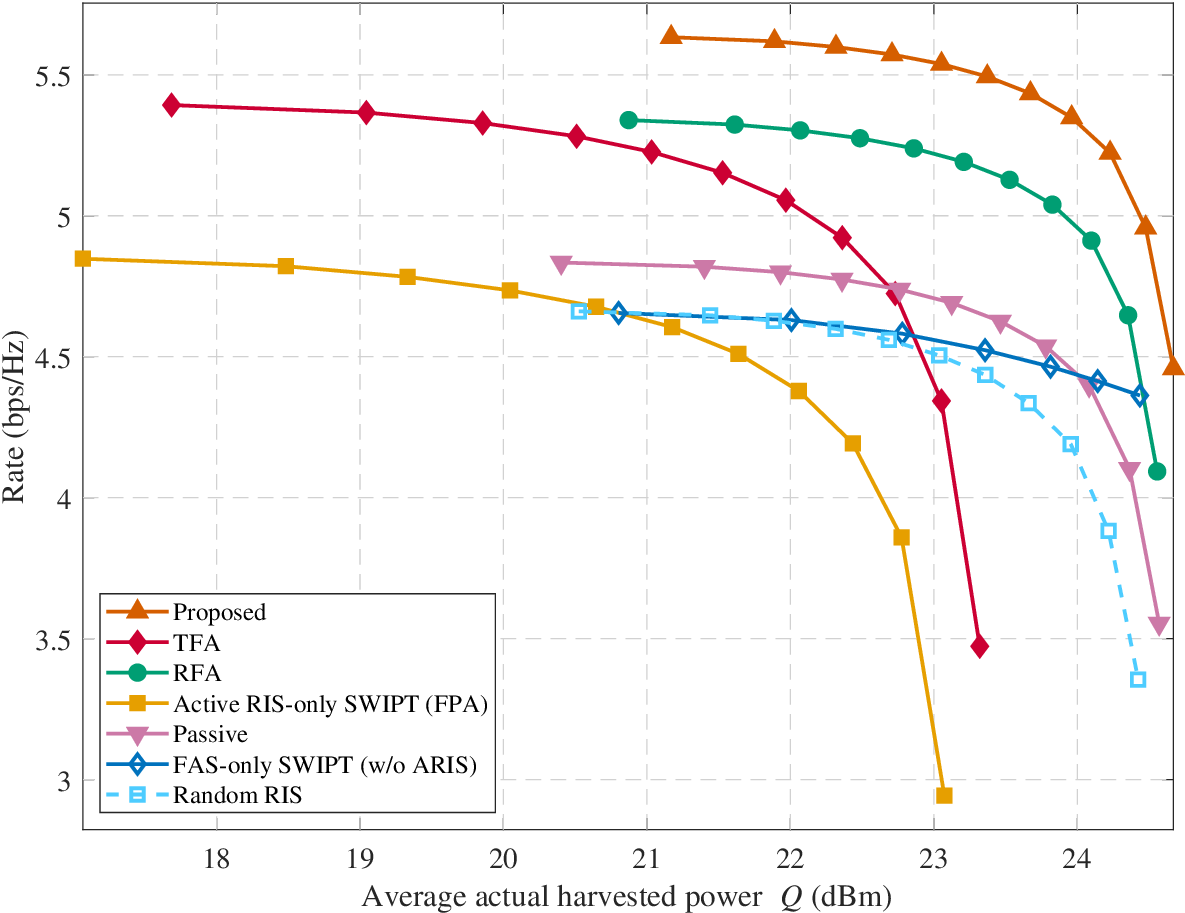}
\caption{\textcolor{black}{Achievable rate versus the average actual harvested power $Q$.}}\label{fig:rate_energy}
\vspace{-4mm}
\end{figure}

\textcolor{black}{Fig.~\ref{fig:rate_energy} examines the numerically achievable tradeoff between IR rate and harvested power by varying the minimum harvested power requirement. The achievable rate decreases as the average actual harvested power $Q$ increases. Along the Proposed curve, the average rate decreases from $5.63$ to $4.46$ bps/Hz as $Q$ increases from approximately $21.17$ to $24.67$ dBm. Directing more power toward the ER can reduce the IR's received SINR for fixed BS and ARIS power budgets. Proposed maintains higher rates than the benchmarks over their displayed overlapping harvested power ranges under the tested settings. Relative to FAS-only SWIPT (w/o ARIS), the additional ARIS-assisted path offers greater flexibility for coordinating information reception and energy delivery. Phase optimization and antenna repositioning can adjust the relative phases of direct and reflected signals to support constructive combining at the IR. The advantage over Random RIS highlights the value of adapting reflection coefficients to the information and energy channels. ARIS amplitude optimization balances useful reflected signal power against amplified noise under the output power constraint. ER repositioning can improve the energy channel, providing additional flexibility for serving the IR while satisfying the harvested power requirement. For $\tau=0.5$, the modeled average RF input power over the displayed range is approximately $20$ to $27.7$ dBm. These predictions follow the linear EH approximation, which simplifies optimization but neglects input-dependent conversion efficiency and rectifier saturation.}

\noindent\textcolor{black}{\textit{EH constraint activity:} We examined variations in the harvested power slack $Q-\bar Q$ and numerical EH constraint activity by sweeping the minimum harvested power requirement.\footnote{\textcolor{black}{Statistics are computed over numerically valid, feasible solutions at each requirement, using linear power units. The EH constraint is classified as numerically active when $|Q-\bar Q|\leq\max(10^{-9}\,\mathrm W,10^{-3}\bar Q)$, where $Q$ and $\bar Q$ are expressed in watts.}} These statistics were computed before cross-threshold candidate selection and subsequent beamforming refinement. At $\bar Q=0$ dBm, Proposed had a mean slack of 124.04 mW and an active-constraint fraction of $0.17\%$. This fraction increased to $45.83\%$ and $76.34\%$ at $\bar Q=20$ and $25$ dBm, respectively. These results indicate a relatively loose default requirement and more frequent EH constraint activity at higher requirements within the tested sweep.}

\begin{figure}
\centering
\includegraphics[width=0.80\columnwidth]{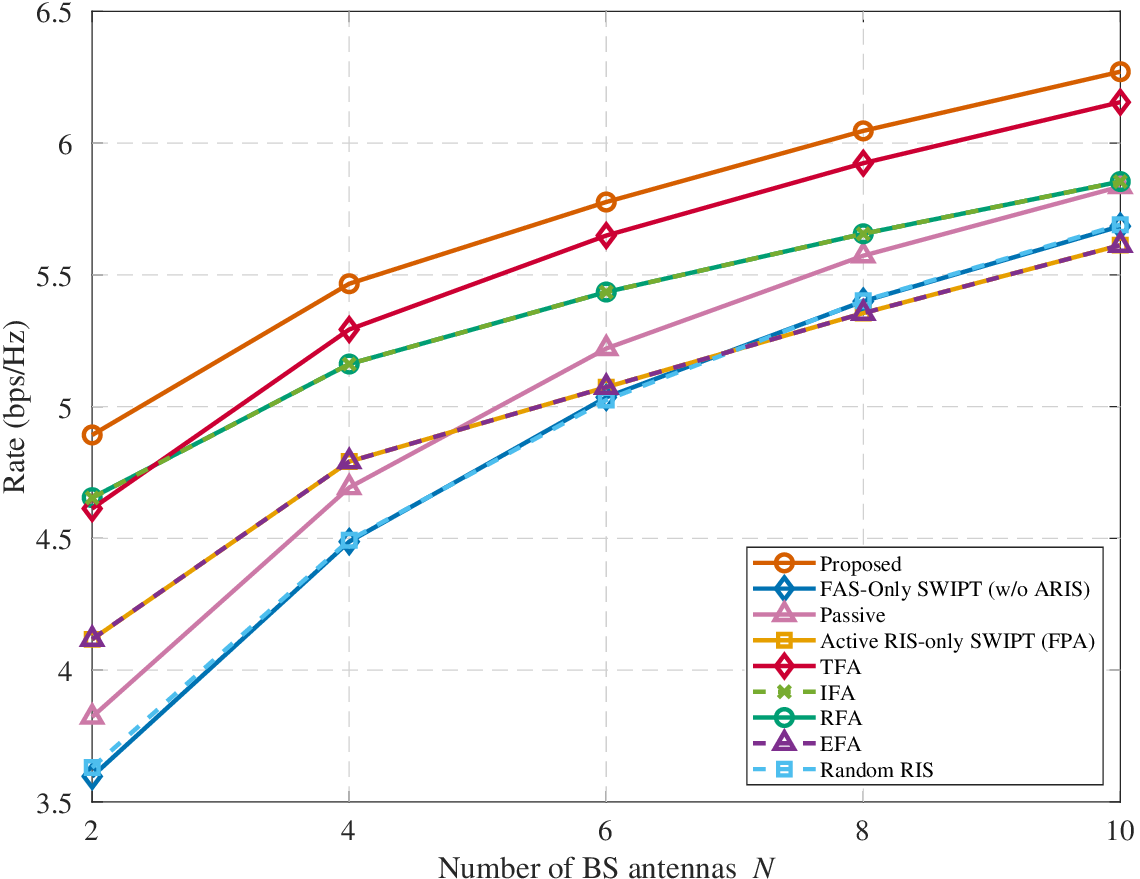}
\caption{Achievable rate versus the number of BS antennas $N$.}\label{fig:antenna_number}
\vspace{-4mm}
\end{figure}

\textcolor{black}{Fig.~\ref{fig:antenna_number} compares rates as the BS array grows, revealing improvements for every scheme but a diminishing relative benefit from antenna position optimization. Proposed achieves the highest average rate, exceeding FPA by $18.8\%$ at $N=2$ and $11.7\%$ at $N=10$. With a larger array, the BS has greater beamforming flexibility to serve the IR while meeting the ER's harvested power requirement. FAS additionally controls multipath phases through antenna repositioning, whereas FPA optimizes beamforming and ARIS coefficients at fixed antenna positions. As the array grows, conventional beamforming can partly compensate for the absence of position optimization. The remaining rate gains must be assessed against implementation-specific hardware and reconfiguration costs.}

\begin{figure}
\centering
\includegraphics[width=0.80\columnwidth]{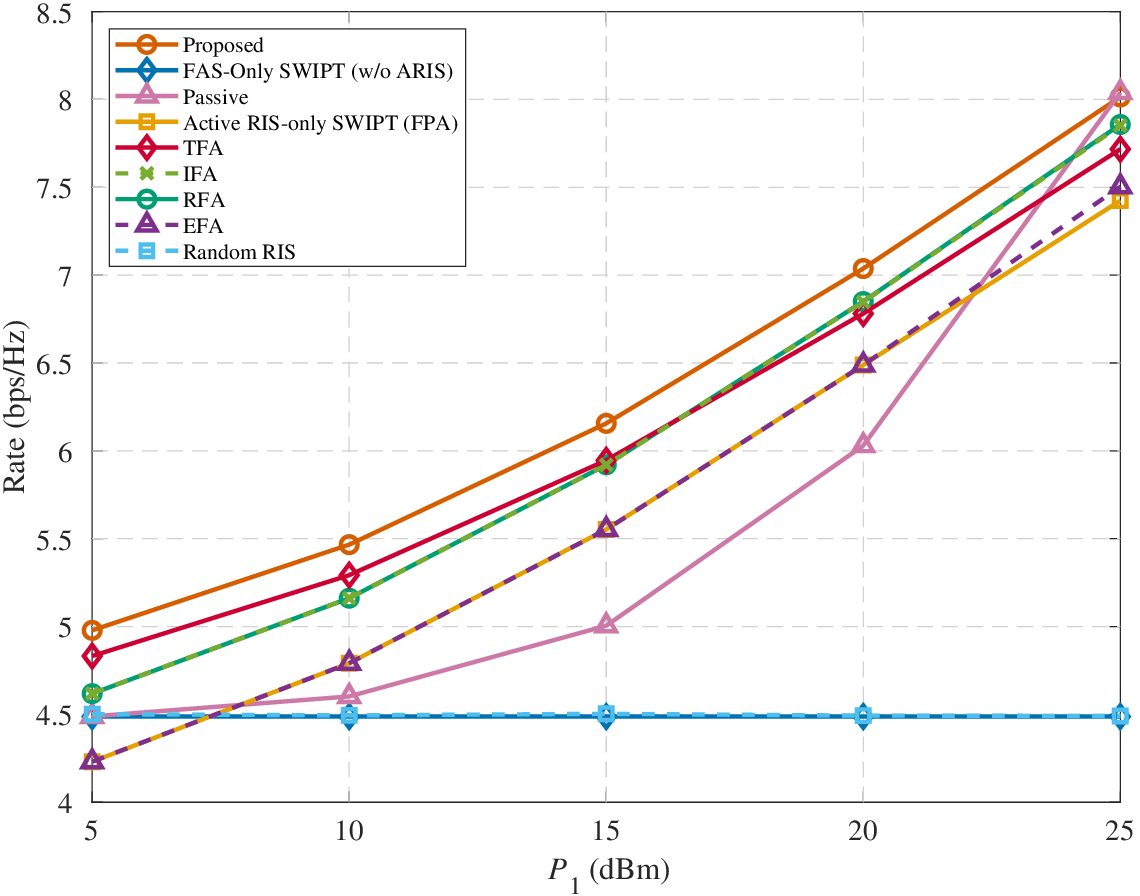}
\caption{\textcolor{black}{Achievable rate versus the ARIS output power budget $P_1$.}}\label{fig:ARIS_power_performance}
\vspace{-4mm}
\end{figure}

\textcolor{black}{Fig.~\ref{fig:ARIS_power_performance} illustrates how the rates of the optimized ARIS schemes and the budget-matched Passive benchmark increase with the power budget. Over $P_1=5$--$25$ dBm, Proposed's relative gain over FPA falls from $17.7\%$ to $7.9\%$. At the upper endpoint, Passive and Proposed deliver $8.04$ and $8.01$ bps/Hz using $3178$ passive and $4$ active elements, respectively. For ARIS, the extra budget supports stronger reflected signals but must also accommodate amplified noise, which limits the received SINR. When the output power budget is tight, antenna position adjustment offers another way to improve the effective channels. Passive instead benefits from additional elements under the adopted budget matching, strengthening coherent combining with many more reflecting elements.}

\begin{figure}
\centering
\includegraphics[width=0.80\columnwidth]{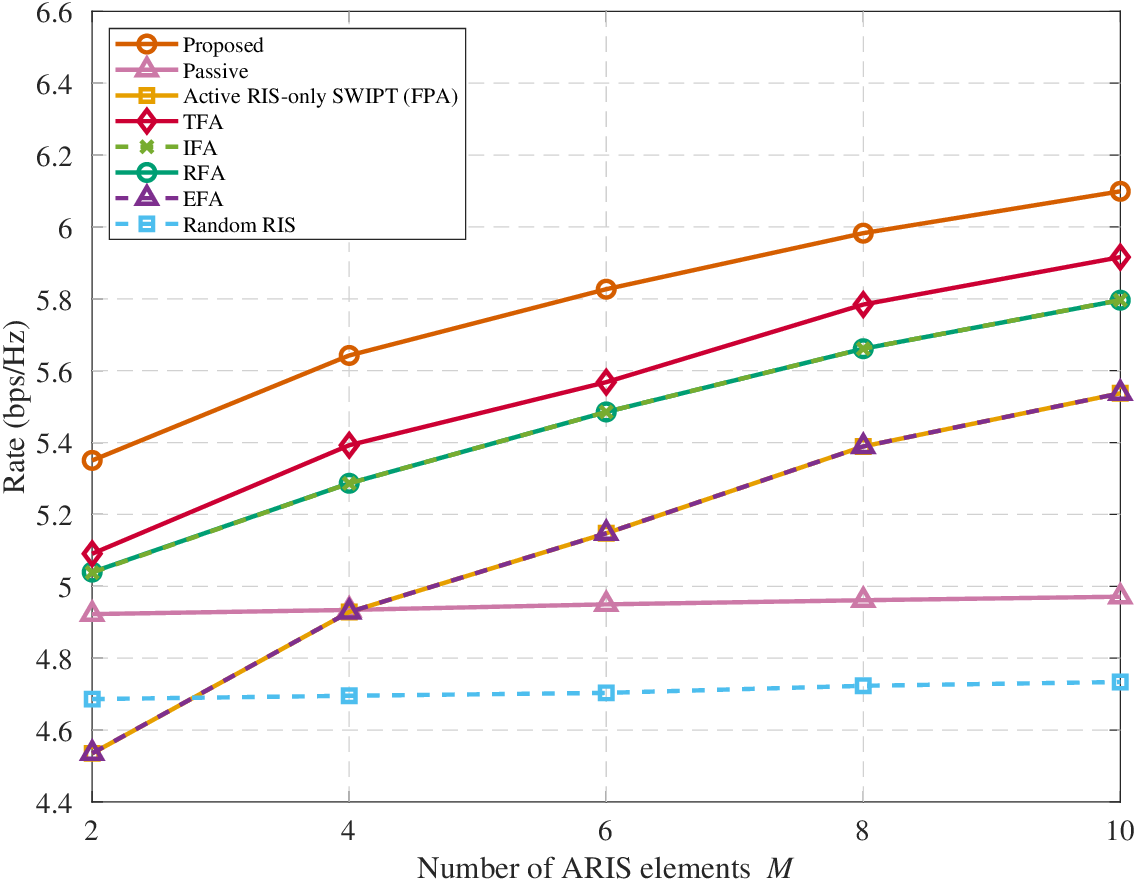}
\caption{Achievable rate versus the number of ARIS reflecting elements $M$.}\label{fig:ARIS_elements}
\vspace{-4mm}
\end{figure}

\textcolor{black}{Fig.~\ref{fig:ARIS_elements} examines the rate increase obtained by adding ARIS elements without changing the output power budget. The relative gain of Proposed over FPA is $18.0\%$ for $M=2$, compared with $10.1\%$ for $M=10$. For Passive, the small rate change accompanies only a modest increase in the budget-matched element count. More controllable elements allow finer adjustment of the reflected field and more effective coherent combining at the IR. FPA shares this reflection-beamforming gain, narrowing the relative contribution of antenna movement as the surface grows. The relative benefit of position optimization is consequently greater when fewer reflecting elements are available.}

\begin{figure}
\centering
\includegraphics[width=0.80\columnwidth]{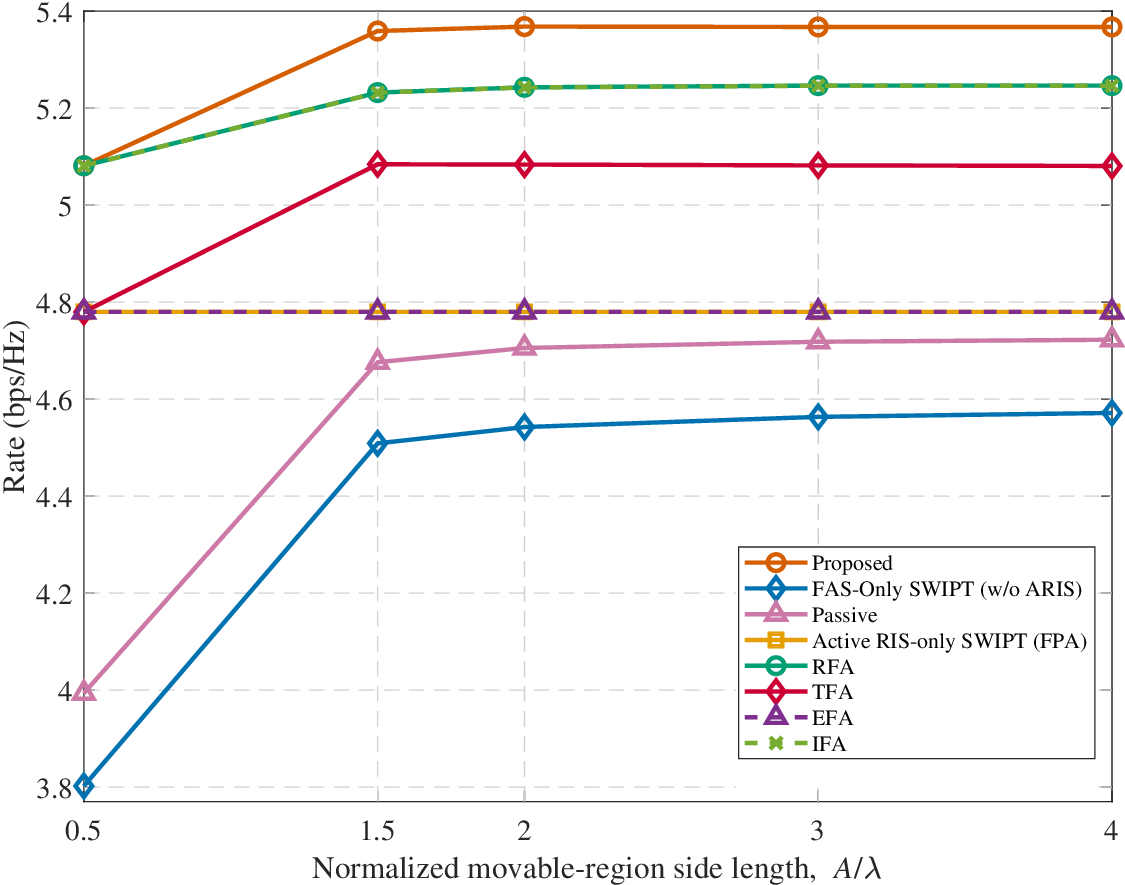}
\caption{\textcolor{black}{Achievable rate versus the normalized FAS movable-region parameter $A/\lambda$.}}\label{fig:moving_range}
\vspace{-4mm}
\end{figure}

\textcolor{black}{Fig.~\ref{fig:moving_range} depicts diminishing rate gains as the movable region expands. Here, $A$ denotes the BS-region side length, whereas each IR/ER region has side length $A/2$. Proposed's average rate rises from $5.0810$ to $5.3679$ bps/Hz as $A/\lambda$ increases from $0.5$ to $2$, with little improvement thereafter. A wider region offers more positions for adjusting multipath phases and improving the effective channels. EFA fixes the BS and IR positions, so ER repositioning influences the IR rate indirectly through the harvested power constraint. Its near-overlap with FPA indicates a limited additional rate benefit in this experiment, consistent with the harvested power margin retained by most final FPA designs. The larger regions characterize performance saturation rather than practical dimensions for compact devices.}

\begin{figure}
\centering
\includegraphics[width=0.80\columnwidth]{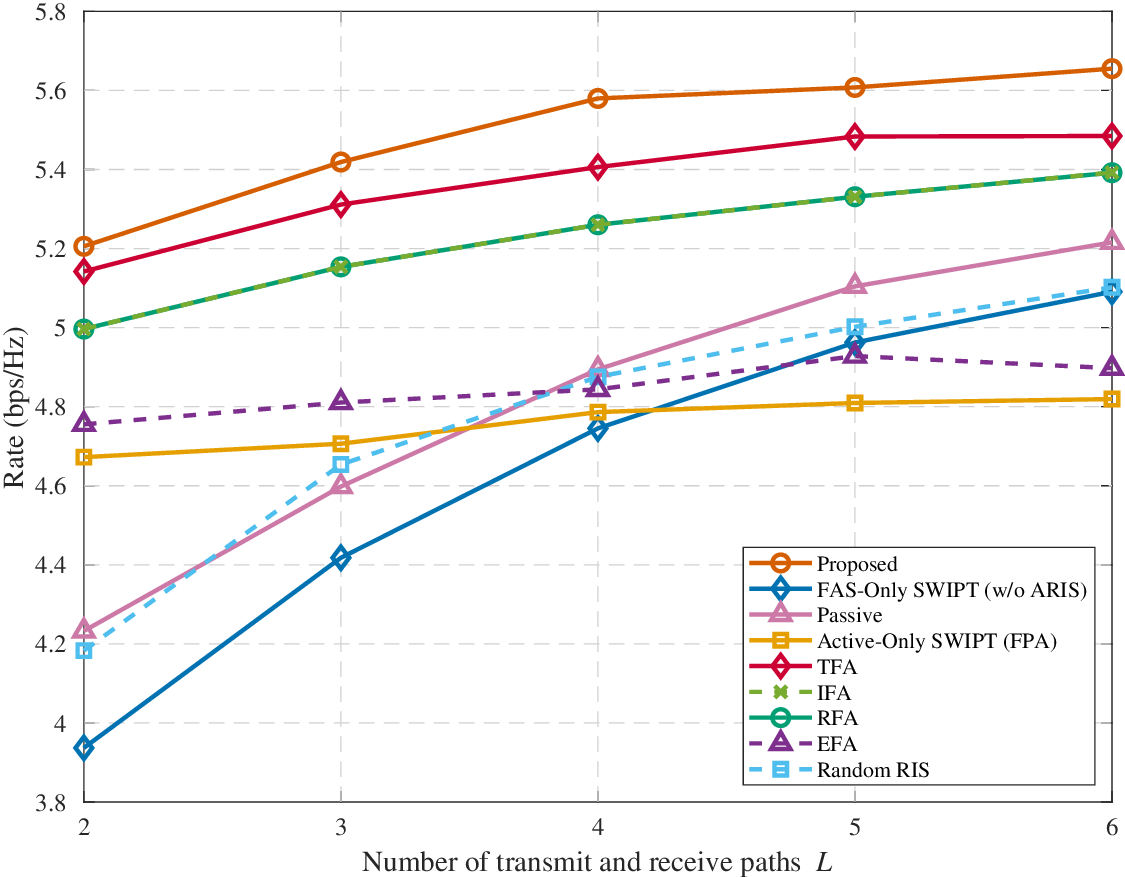}
\caption{Achievable rate versus the number of transmit and receive paths $L$.}\label{fig:path_number}
\vspace{-4mm}
\end{figure}

\textcolor{black}{Fig.~\ref{fig:path_number} reports higher average rates for Proposed than for TFA throughout the path-count sweep. At $L=6$, the two schemes achieve approximately $5.66$ and $5.48$ bps/Hz, respectively. Unlike TFA, Proposed optimizes the receiver positions in addition to the BS antenna positions. IR repositioning changes the relative phases of direct and ARIS-assisted paths, providing an additional means of improving constructive signal combining. ER repositioning instead influences the rate indirectly through the harvested power constraint. The Proposed--TFA comparison therefore reflects the combined rate benefit of IR and ER position optimization. The benefit of joint positioning depends on the angles and gains of the available paths, rather than their number alone.}

\vspace{-2mm}
\section{Conclusion}
\textcolor{black}{This paper proposes a joint FAS and ARIS design to maximize the IR rate while satisfying the ER's harvested power requirement. The AO algorithm combines closed-form Hessian spectral norm bounds for SCA position updates with SDR, FP, and SRCR. Under the adopted surface power accounting, active reflection provides its largest observed relative rate gain over Passive at low BS transmit powers. Position optimization provides comparatively stable relative rate gains over FPA across the tested BS transmit power range. Its relative benefit is greater when BS array or ARIS resources are limited, while larger movable regions yield diminishing returns. Numerical results show decreasing IR rate as harvested power increases under fixed BS and ARIS power budgets. These findings support coordinating antenna positions and ARIS coefficients according to resources, multipath conditions, and the EH requirement. These conclusions apply only to the adopted channel, amplification, and linear EH models, tested parameters, and benchmark configurations.}

\vspace{-2mm}
\appendices
\section{Gradient and Hessian Expressions for SCA-Based Position Optimization}\label{appendix:gradient_f}
This appendix provides the closed-form gradient and Hessian expressions required by the SCA-based fluid antenna position optimization in Section \ref{ssec:FAS}. The IR counterparts for $g_I(\mathbf{q}_I)$ and $h_I(\mathbf{q}_I)$ in Section~\ref{ssec:FAS-IRER} follow the same structure by replacing the coupling coefficients and path parameters with their IR counterparts.

For $f(\mathbf{p}_n)$ in Section~\ref{ssec:FAS}, the gradient vector and Hessian matrix with respect to $\mathbf{p}_n = [x_n, y_n]^T$ are given by
\begin{align}
\nabla f(\mathbf{p}_n) &= \left[\frac{\partial f}{\partial x_n}, \frac{\partial f}{\partial y_n}\right]^T, \\
\nabla^2 f(\mathbf{p}_n) &= \begin{bmatrix} \frac{\partial^2 f}{\partial x_n^2} & \frac{\partial^2 f}{\partial x_n \partial y_n} \\ \frac{\partial^2 f}{\partial x_n \partial y_n} & \frac{\partial^2 f}{\partial y_n^2} \end{bmatrix},
\end{align}
respectively, where we have (\ref{eq:dfdxn})--(\ref{eq:dfdxnyn}) (see next two pages).
\begin{figure*}
\begin{multline}\label{eq:dfdxn}
\frac{\partial f}{\partial x_n}= -\frac{4\pi}{\lambda}[\mathbf{V}]_{n,n} \left( \sum_{s=1}^{L_{t,\text{BR}}-1} \sum_{l=s+1}^{L_{t,\text{BR}}} |\zeta_s||\zeta_l| \sin(\Delta\psi_{\zeta,sl} + \angle(\zeta_s\zeta_l^*))(\sin\theta_{t,\text{BR}}^l\cos\varphi_{t,\text{BR}}^l - \sin\theta_{t,\text{BR}}^s\cos\varphi_{t,\text{BR}}^s)\right.\\
+ \sum_{s=1}^{L_{t,\text{I}}-1} \sum_{l=s+1}^{L_{t,\text{I}}} |\epsilon_s||\epsilon_l| \sin(\Delta\psi_{\epsilon,sl} + \angle(\epsilon_s\epsilon_l^*))
(\sin\theta_{t,\text{I}}^l\cos\varphi_{t,\text{I}}^l - \sin\theta_{t,\text{I}}^s\cos\varphi_{t,\text{I}}^s)\\
\left.+ \sum_{s=1}^{L_{t,\text{BR}}} \sum_{l=1}^{L_{t,\text{I}}} |\zeta_s||\epsilon_l| \sin(\Delta\psi_{\zeta\epsilon,sl} + \angle(\zeta_s\epsilon_l^*))
 (\sin\theta_{t,\text{I}}^l\cos\varphi_{t,\text{I}}^l - \sin\theta_{t,\text{BR}}^s\cos\varphi_{t,\text{BR}}^s) \right)\\
- \frac{4\pi}{\lambda}|a| \left( \sum_{s=1}^{L_{t,\text{BR}}} |\zeta_s| \textcolor{black}{\sin(\psi_{\zeta,s} + \phi_a - \phi_{\zeta,s})} \sin\theta_{t,\text{BR}}^s\cos\varphi_{t,\text{BR}}^s
+ \sum_{s=1}^{L_{t,\text{I}}} |\epsilon_s| \textcolor{black}{\sin(\psi_{\epsilon,s} + \phi_a - \phi_{\epsilon,s})} \sin\theta_{t,\text{I}}^s\cos\varphi_{t,\text{I}}^s \right),
\end{multline}
\hrulefill
\begin{multline}\label{eq:dfdyn}
\frac{\partial f}{\partial y_n} = -\frac{4\pi}{\lambda}[\mathbf{V}]_{n,n} \left( \sum_{s=1}^{L_{t,\text{BR}}-1} \sum_{l=s+1}^{L_{t,\text{BR}}} |\zeta_s||\zeta_l| \sin(\Delta\psi_{\zeta,sl} + \angle(\zeta_s\zeta_l^*))(\cos\theta_{t,\text{BR}}^l - \cos\theta_{t,\text{BR}}^s)\right.\\
+ \sum_{s=1}^{L_{t,\text{I}}-1} \sum_{l=s+1}^{L_{t,\text{I}}} |\epsilon_s||\epsilon_l| \sin(\Delta\psi_{\epsilon,sl} + \angle(\epsilon_s\epsilon_l^*))(\cos\theta_{t,\text{I}}^l - \cos\theta_{t,\text{I}}^s)\\
\left.+ \sum_{s=1}^{L_{t,\text{BR}}} \sum_{l=1}^{L_{t,\text{I}}} |\zeta_s||\epsilon_l| \sin(\Delta\psi_{\zeta\epsilon,sl} + \angle(\zeta_s\epsilon_l^*)) (\cos\theta_{t,\text{I}}^l - \cos\theta_{t,\text{BR}}^s) \right)\\
- \frac{4\pi}{\lambda}|a| \left( \sum_{s=1}^{L_{t,\text{BR}}} |\zeta_s| \textcolor{black}{\sin(\psi_{\zeta,s} + \phi_a - \phi_{\zeta,s})} \cos\theta_{t,\text{BR}}^s
+ \sum_{s=1}^{L_{t,\text{I}}} |\epsilon_s| \textcolor{black}{\sin(\psi_{\epsilon,s} + \phi_a - \phi_{\epsilon,s})} \cos\theta_{t,\text{I}}^s \right),
\end{multline}
\hrulefill
\begin{multline}\label{eq:dfdxn2}
\frac{\partial^2 f}{\partial x_n^2} = -\frac{8\pi^2}{\lambda^2}[\mathbf{V}]_{n,n} \left( \sum_{s=1}^{L_{t,\text{BR}}-1} \sum_{l=s+1}^{L_{t,\text{BR}}} |\zeta_s||\zeta_l| \cos(\Delta\psi_{\zeta,sl} + \angle(\zeta_s\zeta_l^*))(\sin\theta_{t,\text{BR}}^l\cos\varphi_{t,\text{BR}}^l - \sin\theta_{t,\text{BR}}^s\cos\varphi_{t,\text{BR}}^s)^2\right.\\
+ \sum_{s=1}^{L_{t,\text{I}}-1} \sum_{l=s+1}^{L_{t,\text{I}}} |\epsilon_s||\epsilon_l| \cos(\Delta\psi_{\epsilon,sl} + \angle(\epsilon_s\epsilon_l^*))(\sin\theta_{t,\text{I}}^l\cos\varphi_{t,\text{I}}^l - \sin\theta_{t,\text{I}}^s\cos\varphi_{t,\text{I}}^s)^2\\
\left.+ \sum_{s=1}^{L_{t,\text{BR}}} \sum_{l=1}^{L_{t,\text{I}}} |\zeta_s||\epsilon_l| \cos(\Delta\psi_{\zeta\epsilon,sl} + \angle(\zeta_s\epsilon_l^*))
(\sin\theta_{t,\text{I}}^l\cos\varphi_{t,\text{I}}^l - \sin\theta_{t,\text{BR}}^s\cos\varphi_{t,\text{BR}}^s)^2 \right)\\
- \frac{8\pi^2}{\lambda^2}|a| \left( \sum_{s=1}^{L_{t,\text{BR}}} |\zeta_s| \textcolor{black}{\cos(\psi_{\zeta,s} + \phi_a - \phi_{\zeta,s})} (\sin\theta_{t,\text{BR}}^s\cos\varphi_{t,\text{BR}}^s)^2+ \sum_{s=1}^{L_{t,\text{I}}} |\epsilon_s| \textcolor{black}{\cos(\psi_{\epsilon,s} + \phi_a - \phi_{\epsilon,s})} (\sin\theta_{t,\text{I}}^s\cos\varphi_{t,\text{I}}^s)^2 \right),
\end{multline}
\hrulefill
\begin{multline}\label{eq:dfdyn2}
\frac{\partial^2 f}{\partial y_n^2} = -\frac{8\pi^2}{\lambda^2}[\mathbf{V}]_{n,n} \left( \sum_{s=1}^{L_{t,\text{BR}}-1} \sum_{l=s+1}^{L_{t,\text{BR}}} |\zeta_s||\zeta_l| \cos(\Delta\psi_{\zeta,sl} + \angle(\zeta_s\zeta_l^*))(\cos\theta_{t,\text{BR}}^l - \cos\theta_{t,\text{BR}}^s)^2\right.\\
+ \sum_{s=1}^{L_{t,\text{I}}-1} \sum_{l=s+1}^{L_{t,\text{I}}} |\epsilon_s||\epsilon_l| \cos(\Delta\psi_{\epsilon,sl} + \angle(\epsilon_s\epsilon_l^*))
(\cos\theta_{t,\text{I}}^l - \cos\theta_{t,\text{I}}^s)^2\\
\left.+ \sum_{s=1}^{L_{t,\text{BR}}} \sum_{l=1}^{L_{t,\text{I}}} |\zeta_s||\epsilon_l| \cos(\Delta\psi_{\zeta\epsilon,sl} + \angle(\zeta_s\epsilon_l^*))(\cos\theta_{t,\text{I}}^l - \cos\theta_{t,\text{BR}}^s)^2 \right)\\
- \frac{8\pi^2}{\lambda^2}|a| \left( \sum_{s=1}^{L_{t,\text{BR}}} |\zeta_s| \textcolor{black}{\cos(\psi_{\zeta,s} + \phi_a - \phi_{\zeta,s})} (\cos\theta_{t,\text{BR}}^s)^2+ \sum_{s=1}^{L_{t,\text{I}}} |\epsilon_s| \textcolor{black}{\cos(\psi_{\epsilon,s} + \phi_a - \phi_{\epsilon,s})} (\cos\theta_{t,\text{I}}^s)^2 \right),
\end{multline}
\hrulefill
\end{figure*}

\begin{figure*}
\begin{multline}\label{eq:dfdxnyn}
\frac{\partial^2 f}{\partial x_n \partial y_n} = -\frac{8\pi^2}{\lambda^2}[\mathbf{V}]_{n,n} \left( \sum_{s=1}^{L_{t,\text{BR}}-1} \sum_{l=s+1}^{L_{t,\text{BR}}} |\zeta_s||\zeta_l| \cos(\Delta\psi_{\zeta,sl} + \angle(\zeta_s\zeta_l^*))\times\right.\\
(\sin\theta_{t,\text{BR}}^l\cos\varphi_{t,\text{BR}}^l - \sin\theta_{t,\text{BR}}^s\cos\varphi_{t,\text{BR}}^s)(\cos\theta_{t,\text{BR}}^l - \cos\theta_{t,\text{BR}}^s)\\
+ \sum_{s=1}^{L_{t,\text{I}}-1} \sum_{l=s+1}^{L_{t,\text{I}}} |\epsilon_s||\epsilon_l| \cos(\Delta\psi_{\epsilon,sl} + \angle(\epsilon_s\epsilon_l^*))
(\sin\theta_{t,\text{I}}^l\cos\varphi_{t,\text{I}}^l - \sin\theta_{t,\text{I}}^s\cos\varphi_{t,\text{I}}^s)(\cos\theta_{t,\text{I}}^l - \cos\theta_{t,\text{I}}^s)\\
\left.+ \sum_{s=1}^{L_{t,\text{BR}}} \sum_{l=1}^{L_{t,\text{I}}} |\zeta_s||\epsilon_l| \cos(\Delta\psi_{\zeta\epsilon,sl} + \angle(\zeta_s\epsilon_l^*))
(\sin\theta_{t,\text{I}}^l\cos\varphi_{t,\text{I}}^l - \sin\theta_{t,\text{BR}}^s\cos\varphi_{t,\text{BR}}^s)(\cos\theta_{t,\text{I}}^l - \cos\theta_{t,\text{BR}}^s) \right)\\
- \frac{8\pi^2}{\lambda^2}|a| \left( \sum_{s=1}^{L_{t,\text{BR}}} |\zeta_s| \textcolor{black}{\cos(\psi_{\zeta,s} + \phi_a - \phi_{\zeta,s})}\sin\theta_{t,\text{BR}}^s\cos\varphi_{t,\text{BR}}^s \cos\theta_{t,\text{BR}}^s \right.\\
\left.+ \sum_{s=1}^{L_{t,\text{I}}} |\epsilon_s| \textcolor{black}{\cos(\psi_{\epsilon,s} + \phi_a - \phi_{\epsilon,s})}\sin\theta_{t,\text{I}}^s\cos\varphi_{t,\text{I}}^s \cos\theta_{t,\text{I}}^s \right)
\end{multline}
\hrulefill
\end{figure*}

\vspace{-2mm}
\section{Derivation of ${\kappa}_n$}\label{appendix:kappa}
Here, we derive a closed-form upper bound on the spectral norm of the Hessian matrix $\nabla^2 f(\mathbf{p}_n)$, i.e., $\left \| \nabla ^2{f}(\mathbf{p}_n) \right \| \leq {\kappa}_n$, based on the expressions in Appendix~\ref{appendix:gradient_f}.

From the Hessian expressions in Appendix~\ref{appendix:gradient_f}, by applying the triangle inequality and using $|\cos(\cdot)| \leq 1$, $|\sin\theta\cos\varphi| \leq 1$, $|\cos\theta| \leq 1$, we obtain
\begin{align}
&\left|\frac{\partial^2 f}{\partial x_n^2}\right|, \left|\frac{\partial^2 f}{\partial y_n^2}\right|, \left|\frac{\partial^2 f}{\partial x_n \partial y_n}\right| \leq \frac{32\pi^2}{\lambda^2} [\mathbf{V}]_{n,n} \nonumber \\
&\left(\sum_{s=1}^{L_{t,\text{BR}}-1} \sum_{l=s+1}^{L_{t,\text{BR}}} |\zeta_s||\zeta_l| + \sum_{s=1}^{L_{t,\text{I}}-1} \sum_{l=s+1}^{L_{t,\text{I}}} |\epsilon_s||\epsilon_l| + \sum_{s=1}^{L_{t,\text{BR}}} \sum_{l=1}^{L_{t,\text{I}}} |\zeta_s||\epsilon_l| \right) \nonumber \\
&+ \frac{8\pi^2}{\lambda^2} |a| \left( \sum_{s=1}^{L_{t,\text{BR}}} |\zeta_s| + \sum_{s=1}^{L_{t,\text{I}}} |\epsilon_s| \right).
\end{align}
Since $\left \| \nabla ^2{f} \right \| \leq \left \| \nabla ^2{f} \right \|_F = \sqrt{f_{xx}^2 + f_{yy}^2 + 2f_{xy}^2}$, substituting the above bounds yields
\begin{align}
\left \| \nabla ^2{f}(\mathbf{p}_n) \right \| &\leq \frac{64\pi^2}{\lambda^2} [\mathbf{V}]_{n,n} \left( \sum_{s=1}^{L_{t,\text{BR}}-1} \sum_{l=s+1}^{L_{t,\text{BR}}} |\zeta_s||\zeta_l|\right. \nonumber \\
&\left.+ \sum_{s=1}^{L_{t,\text{I}}-1} \sum_{l=s+1}^{L_{t,\text{I}}} |\epsilon_s||\epsilon_l| + \sum_{s=1}^{L_{t,\text{BR}}} \sum_{l=1}^{L_{t,\text{I}}} |\zeta_s||\epsilon_l| \right) \nonumber \\
&+ \frac{16\pi^2}{\lambda^2} |a| \left( \sum_{s=1}^{L_{t,\text{BR}}} |\zeta_s| + \sum_{s=1}^{L_{t,\text{I}}} |\epsilon_s| \right) = {\kappa}_n.
\end{align}


\begin{thebibliography}{99}
\bibitem{wong2020fluid}
K.~K.~Wong, A.~Shojaeifard, K.-F.~Tong, and Y.~Zhang, ``Fluid antenna systems,'' \emph{IEEE Trans. Wireless Commun.}, vol.~20, no.~3, pp.~1950--1962, Mar. 2021.
\bibitem{wong2020performance}
K.~K.~Wong, A.~Shojaeifard, K.-F.~Tong, and Y.~Zhang, ``Performance limits of fluid antenna systems,'' \emph{IEEE Commun. Lett.}, vol.~24, no.~11, pp.~2469--2472, Nov. 2020.

\bibitem{wong2022bruce}
K. K. Wong, K.-F. Tong, Y.~Shen, Y.~Chen, and Y.~Zhang, ``Bruce lee-inspired fluid antenna system: Six research topics and the potentials for 6G,'' \emph{Frontiers Commun. \& Netw.}, vol.~3, p. 853416, 2022.
\bibitem{new2024tutorial}
W.~K.~New \emph{et al.}, ``A tutorial on fluid antenna system for 6G networks: Encompassing communication theory, optimization methods and hardware designs,'' \emph{IEEE Commun. Surv. Tuts.}, vol.~27, no.~4, pp.~2325--2377, Aug. 2025.
\bibitem{NewJSAC26}
W.~K.~New \emph{et al.}, ``Fluid antenna systems: Redefining reconfigurable wireless communications,'' \emph{IEEE J. Sel. Areas Commun.}, vol.~44, pp.~1013--1044, 2026.
\bibitem{LuFAS25}
H.~Hong \emph{et al.}, ``A contemporary survey on fluid antenna systems: Fundamentals and networking perspectives,'' \emph{IEEE Trans. Netw. Sci. Eng.}, vol.~13, pp.~2305--2328, 2026.
\bibitem{lu2025_fluid_antennas_mag}
W.-J.~Lu {\em et al.}, ``Fluid antennas: Reshaping intrinsic properties for flexible radiation characteristics in intelligent wireless networks,'' {\em IEEE Commun. Mag.}, vol.~63, no.~5, pp.~40--45, May~2025.
\bibitem{wu2025principles}
T.~Wu, K.~Zhi, J.~Yao, X.~Lai, J.~Zheng, H.~Niu, M.~Elkashlan, K.-K. Wong, C.-B. Chae, Z.~Ding, G.~K. Karagiannidis, M.~Debbah, and C.~Yuen, ``Fluid antenna systems enabling 6G: Principles, applications, and research directions,'' \emph{IEEE Wireless Commun.}, pp. 1--9, 2025.
\bibitem{Bepari-2026}
D. Bepari {\em et al.}, ``Fluid antennas: Pioneering a new era in next-generation wireless communications,'' {\em IEEE Commun. Surv. \& Tuts.}, vol. 28, pp. 5596--5631, 2026.

\bibitem{zhu2024historical}
L.~Zhu and K.~K.~Wong, ``Historical review of fluid antennas and movable antennas,'' \emph{arXiv preprint}, \url{arXiv:2401.02362v2}, 2024.
\bibitem{shen2026design}
Y.~Shen \emph{et al.}, ``Design and experimental validation of mmWave surface wave enabled fluid antennas for future wireless communications,'' \emph{IEEE Antennas \& Wireless Propag. Lett.}, vol. 25, no. 4, pp. 1467--1471, Apr. 2026.
\bibitem{wang2026_em_reconfig_fas}
R.~Wang {\em et al.}, ``Electromagnetically reconfigurable fluid antenna system for wireless communications: Design, modeling, algorithm, fabrication, and experiment,'' {\em IEEE J. Sel. Areas Commun.}, vol. 44, pp. 1464--1479, 2026.
\bibitem{zhang2025pixel}
J.~Zhang \emph{et al.}, ``A novel pixel-based reconfigurable antenna applied in fluid antenna systems with high switching speed,'' \emph{IEEE Open J. Antennas Propag.}, vol.~6, no.~1, pp.~212--228, Feb. 2025.
\bibitem{liu2025_wideband_pixel_fas}
B. Liu, T. Wu, K. K. Wong, H. Wong, and K. F. Tong, ``Wideband pixel-based fluid antenna system: An antenna design for smart city,'' {\em IEEE Internet Things J.}, vol. 13, no. 4, pp. 6850--6862, Feb. 2026.
\bibitem{wong2026_pixel_meet_fas}
K. K. Wong, C. Wang, S. Shen, C.-B. Chae and R. Murch, ``Reconfigurable pixel antennas meet fluid antenna systems: A paradigm shift to electromagnetic signal and information processing,'' {\em IEEE Wireless Commun.}, vol. 33, no. 1, pp. 191--198, Feb. 2026.
\bibitem{Liu-meta}
B. Liu, K.-F. Tong, K. K. Wong, C.-B. Chae, and H. Wong, ``Programmable meta-fluid antenna for spatial multiplexing in fast fluctuating radio channels,'' {\em Optics Express}, vol. 33, no. 13, pp. 28898--28915, 2025.
\bibitem{Zhang-jsac2026}
S. Zhang {\em et al.}, ``Fluid antenna systems enabled by reconfigurable holographic surfaces: Beamforming design and experimental validation,'' {\em IEEE J. Select. Areas Commun.}, vol. 44, pp. 1417--1431, 2026.

\bibitem{new2023fluid}
W.~K. New, K.-K. Wong, H.~Xu, K.-F. Tong, and C.-B. Chae, ``Fluid antenna system: New insights on outage probability and diversity gain,'' \emph{IEEE Transactions on Wireless Communications}, vol.~23, no.~1, pp. 128--140, 2023.
\bibitem{Ghadi23copula}
F. Rostami Ghadi, K. K. Wong, F. J. L\'{o}pez-Mart\'{i}nez and K.-F. Tong, ``Copula-based performance analysis for fluid antenna systems under arbitrary fading channels,'' \emph{IEEE Commun. Lett.}, vol.~27, no.~11, pp.~3068--3072, Nov. 2023.
\bibitem{GhadiCopula24}
F.~Rostami~Ghadi \emph{et al.}, ``A Gaussian copula approach to the performance analysis of fluid antenna systems,'' \emph{IEEE Trans. Wireless Commun.}, vol.~23, no.~11, pp.~17573--17585, Nov. 2024.
 \bibitem{BC24}
P.~Ram\'{i}rez-Espinosa, D.~Morales-Jimenez, and K.~K.~Wong, ``A new spatial block-correlation model for fluid antenna systems,'' \emph{IEEE Trans. Wireless Commun.}, vol.~23, no.~11, pp.~15829--15843, Nov. 2024.
\bibitem{new2023information}
W.~K.~New, K.~K.~Wong, H.~Xu, K.-F.~Tong, and C.-B.~Chae, ``An information-theoretic characterization of MIMO-FAS: Optimization, diversity-multiplexing tradeoff and $q$-outage capacity,'' \emph{IEEE Trans. Wireless Commun.}, vol.~23, no.~6, pp.~5541--5556, Jun. 2024.
\bibitem{wu2026scalable}
T.~Wu \emph{et~al.}, ``Scalable FAS: A new paradigm for array signal processing,'' \emph{IEEE J. Sel. Topics Signal Process.}, early access, 2026, doi: 10.1109/JSTSP.2026.3673981.

\bibitem{XuCE24}
H.~Xu \emph{et al.}, ``Channel estimation for FAS-assisted multiuser mmWave systems,'' \emph{IEEE Commun. Lett.}, vol.~28, no.~3, pp.~632--636, Mar. 2024.
\bibitem{NewCE25}
W.~K.~New \emph{et al.}, ``Channel estimation and reconstruction in fluid antenna system: Oversampling is essential,'' \emph{IEEE Trans. Wireless Commun.}, vol.~24, no.~1, pp.~309--322, Jan. 2025.

\bibitem{wong2021fluid}
K.~K.~Wong and K.~F.~Tong, ``Fluid antenna multiple access,'' \emph{IEEE Trans. Wireless Commun.}, vol.~21, no.~7, pp.~4801--4815, Jul. 2022.
\bibitem{WongsFAMA}
K.~K.~Wong, D.~Morales-Jimenez, K.~F.~Tong, and C.-B.~Chae, ``Slow fluid antenna multiple access,'' \emph{IEEE Trans. Commun.}, vol.~71, no.~5, pp.~2831--2846, May 2023.
\bibitem{fama-overview2026}
H. Hong {\em et al.}, ``Fluid antenna multiple access for 6G: A holistic review,'' {\em IEEE Open J. Commun. Soc.}, vol. 7, pp. 2607--2633, 2026.

\bibitem{tang2023_secret_fas}
B.~Tang {\em et al.}, ``Fluid antenna enabling secret communications,'' {\em IEEE Commun. Lett.}, vol.~27, no.~6, pp.~1491--1495, Jun.~2023.
\bibitem{ghadi2024physical}
F.~Rostami~Ghadi \emph{et al.}, ``Physical layer security over fluid antenna systems: Secrecy performance analysis,'' \emph{IEEE Trans. Wireless Commun.}, vol.~23, no.~12, pp.~18201--18213, Dec. 2024.
\bibitem{WangISAC24}
C.~Wang \emph{et al.}, ``Fluid antenna system liberating multiuser MIMO for ISAC via deep reinforcement learning,'' \emph{IEEE Trans. Wireless Commun.}, vol.~23, no.~9, pp.~10879--10894, Sep. 2024.
\bibitem{zou2024shifting}
J.~Zou {\em et al.}, ``Shifting the ISAC trade-off with fluid antenna systems,'' {\em IEEE Wireless Commun. Lett.}, vol.~13, no.~12, pp.~3479--3483, Dec.~2024.
\bibitem{zhou2024_fas_isac_wcl}
L.~Zhou, J.~Yao, M.~Jin, T.~Wu, and K.~K.~Wong, ``Fluid antenna-assisted ISAC systems,'' {\em IEEE Wireless Commun. Lett.}, vol.~13, no.~12, pp.~3533--3537, Dec.~2024.

\bibitem{wu2021intelligent}
Q.~Wu, S.~Zhang, B.~Zheng, C.~You, and R.~Zhang, ``Intelligent reflecting surface-aided wireless communications: A tutorial,'' \emph{IEEE Trans. Commun.}, vol.~69, no.~5, pp. 3313--3351, May 2021.
\bibitem{yu2024phase}
\textcolor{black}{X.~Yu and D.~Li, ``Phase Shift Compression for Control Signaling Reduction in IRS-Aided Wireless Systems: Global Attention and Lightweight Design,'' \emph{IEEE Trans. Wireless Commun.}, vol.~23, no.~8, pp.~8528--8541, Aug.~2024, doi: 10.1109/TWC.2024.3351755.}
\bibitem{yu2026phase}
\textcolor{black}{X.~Yu and D.~Li, ``Phase Shift Information Compression in IRS-Aided Wireless Systems: Challenges and Opportunities,'' \emph{IEEE Commun. Mag.}, vol.~64, no.~6, pp.~118--125, Jun.~2026, doi: 10.1109/MCOM.001.2500249.}
\bibitem{long2021active}
R.~Long, Y.-C. Liang, Y.~Pei, and E.~G. Larsson, ``Active reconfigurable intelligent surface-aided wireless communications,'' \emph{IEEE Trans. Wireless Commun.}, vol.~20, no.~8, pp. 4962--4975, Aug. 2021.
\bibitem{zhang2022active}
Z.~Zhang {\em et al.}, ``Active RIS vs. passive RIS: Which will prevail in 6G?'' \emph{IEEE Trans. Commun.}, vol.~71, no.~3, pp. 1707--1725, Mar. 2023.

\bibitem{clerckx2021wireless}
B.~Clerckx, K.~Huang, L.~R. Varshney, S.~Ulukus, and M.-S. Alouini, ``Wireless power transfer for future networks: Signal processing, machine learning, computing, and sensing,'' \emph{IEEE J. Select. Topics Sig. Process.}, vol.~15, no.~5, pp. 1060--1094, Aug. 2021.
\bibitem{wei2021resource}
Z.~Wei, X.~Yu, D.~W.~K. Ng, and R.~Schober, ``Resource allocation for simultaneous wireless information and power transfer systems: A tutorial overview,'' \emph{Proc. IEEE}, vol. 110, no.~1, pp. 127--149, Jan. 2022.
\bibitem{zhao2021irs}
Y.~Zhao, B.~Clerckx, and Z.~Feng, ``IRS-aided SWIPT: Joint waveform, active and passive beamforming design under nonlinear harvester model,'' \emph{IEEE Trans. Commun.}, vol.~70, no.~2, pp. 1345--1359, Feb. 2022.
\bibitem{khalili2021multi}
A.~Khalili, S.~Zargari, Q.~Wu, D.~W.~K. Ng, and R.~Zhang, ``Multi-objective resource allocation for IRS-aided SWIPT,'' \emph{IEEE Wireless Commun. Lett.}, vol.~10, no.~6, pp. 1324--1328, Jun. 2021.
\bibitem{ren2023transmission}
H.~Ren {\em et al.}, ``Transmission design for active RIS-aided simultaneous wireless information and power transfer,'' \emph{IEEE Wireless Commun. Lett.}, vol.~12, no.~4, pp. 600--604, Apr. 2023.

\bibitem{zhou2025fluid}
L.~Zhou {\em et al.}, ``Fluid antenna-assisted simultaneous wireless information and power transfer systems,'' \emph{IEEE Trans. Veh. Technol.}, vol.~74, no.~5, pp. 8285--8290, May 2025.
\bibitem{ghadi2024ris}
F.~Rostami~Ghadi \emph{et al.}, ``On performance of RIS-aided fluid antenna systems,'' \emph{IEEE Wireless Commun. Lett.}, vol.~13, no.~8, pp.~2175--2179, Aug. 2024.
\bibitem{yao2025fas}
J.~Yao {\em et al.}, ``FAS versus ARIS: Which is more important for FAS-ARIS communication systems?'' \emph{IEEE Trans. Wireless Commun.}, vol.~25, pp. 2075--2091, 2026.

\bibitem{sun2017mm}
Y.~Sun, P.~Babu, and D.~P. Palomar, ``Majorization-minimization algorithms in signal processing, communications, and machine learning,'' \emph{IEEE Trans. Sig. Process.}, vol.~65, no.~3, pp. 794--816, Feb. 2017.

\bibitem{cao2017sequential}
P.~Cao, J.~Thompson, and H.~V. Poor, ``A sequential constraint relaxation algorithm for rank-one constrained problems,'' in Proc. \emph{Euro. Sig. Process. Conf. (EUSIPCO)}, pp. 1060--1064, 28 Aug.-2 Sept. 2017, Kos, Greece.
\bibitem{henrion2013optimization}
\textcolor{black}{D.~Henrion, ``Optimization on linear matrix inequalities for polynomial systems control,'' \emph{Les cours du C.I.R.M.}, vol.~3, no.~1, pp.~1--44, 2013, doi: 10.5802/ccirm.17.}
\end{thebibliography}
\end{document}